\documentclass[sigconf]{acmart}

\AtBeginDocument{%
  }

\usepackage{bm}

\usepackage{amssymb}
\usepackage{pifont}
\usepackage{subfig}
\usepackage{wrapfig}
\usepackage{makecell}
\usepackage{verbatim}
\usepackage[nameinlink]{cleveref}
\usepackage{multirow}
\usepackage{colortbl}
\usepackage{fontawesome5}
\usepackage{stfloats} 

\usepackage{glossaries}
\makeglossaries
\glsdisablehyper 
\newacronym{lads}{LADs}{Learning analytics dashboards}
\newacronym{rite}{RITE}{Rapid Iterative Testing and Evaluation}
\newacronym{ema}{EMA}{ecological memomentary assessment}

\definecolor{green}{rgb}{0.08, 0.47, 0.16}
\definecolor{darkblue}{HTML}{0C0893} 
\definecolor{brilliantlavender}{rgb}{0.6, 0.4, 0.8}
\definecolor{candypink}{rgb}{0.89, 0.44, 0.48}
\definecolor{lightpurple}{rgb}{0.8, 0.5, 0.98}
\definecolor{violet}{rgb}{0.96, 0.5, 0.5}
\definecolor{asparagus}{rgb}{0.53, 0.66, 0.42}
\definecolor{darkpastelpurple}{rgb}{0.59, 0.44, 0.84}
\definecolor{mediumslateblue}{rgb}{0.48, 0.41, 0.93}
\definecolor{darkpurple}{HTML}{4B569B}
\definecolor{lightred}{HTML}{E76547}
\definecolor{rowgray}{RGB}{237,240,245}
\definecolor{blue}{HTML}{d3e2f1}

\newcolumntype{C}[1]{>{\centering\let\newline\\\arraybackslash\hspace{0pt}}m{#1}}
\newcolumntype{R}[1]{>{\raggedleft\let\newline\\\arraybackslash\hspace{0pt}}m{#1}}
\newcolumntype{N}[1]{>{\raggedright\arraybackslash\setlength{\parindent}{0pt}}p{#1}}

\newcommand{\etal}{et al.}

\newcommand\system[1]{\textcolor{black}{SEEN}}

\newcolumntype{L}[1]{%
  >{\raggedright\arraybackslash
    \hyphenpenalty=10000
    \exhyphenpenalty=10000}p{#1}}
\newcommand{\revision}[1]{#1}
\colorlet{tblbandA}{rowgray}            
\definecolor{tblbandB}{HTML}{E8EAF5}    
\DeclareRobustCommand{\tblswatch}[2]{\begingroup\setlength{\fboxsep}{1.5pt}%
  \vphantom{#2}\smash{\colorbox{#1}{#2}}\endgroup}
\DeclareRobustCommand{\lightgray}[1]{\tblswatch{tblbandA}{#1}}
\DeclareRobustCommand{\lightpurple}[1]{\tblswatch{tblbandB}{#1}}

\definecolor{nord0}{HTML}{2E3440}   
\definecolor{nord3}{HTML}{4C566A}
\definecolor{nord4}{HTML}{D8DEE9}   
\definecolor{nord5}{HTML}{E5E9F0}
\definecolor{nord6}{HTML}{ECEFF4}
\definecolor{nord8}{HTML}{88C0D0}   
\definecolor{nord10}{HTML}{5E81AC}
\definecolor{nord13}{HTML}{EBCB8B}  
\definecolor{nord14}{HTML}{A3BE8C}
\colorlet{tblrule}{nord4}
\colorlet{tblband}{nord6}
\colorlet{tblgroupbg}{nord6}  
\colorlet{tblownbg}{nord4}    

\newcolumntype{B}[1]{>{\raggedright\arraybackslash\hyphenpenalty=10000\exhyphenpenalty=10000\bfseries}p{#1}}
\newcolumntype{M}[1]{>{\raggedright\arraybackslash\hyphenpenalty=10000\exhyphenpenalty=10000}m{#1}}
\newcolumntype{Z}[1]{>{\raggedright\arraybackslash\hyphenpenalty=10000\exhyphenpenalty=10000\bfseries}m{#1}}
\newcommand{\tblsep}{\arrayrulecolor{tblrule}\specialrule{0.3pt}{2.2pt}{2.2pt}\arrayrulecolor{black}}
\newcommand{\tblstyle}{\renewcommand{\arraystretch}{1.05}\setlength{\tabcolsep}{5pt}}

\newcommand{\tblzebra}{\tblstyle\renewcommand{\arraystretch}{1.25}\renewcommand{\tblsep}{}}
\newcommand{\tblbands}{\tblstyle\renewcommand{\arraystretch}{1.25}\renewcommand{\tblsep}{}}
\newcommand{\tblshade}{\rowcolor{rowgray}}

\colorlet{tblinnerc}{nord4!80!nord3}
\newcommand{\tblrowline}{\arrayrulecolor{tblinnerc}\specialrule{\arrayrulewidth}{0pt}{0pt}\arrayrulecolor{black}}
\newcommand{\tblinner}[2]{\noalign{\hbox{{\color{#1}\vrule height\arrayrulewidth width\dimexpr#2+2\tabcolsep\relax}{\color{tblinnerc}\vrule height\arrayrulewidth width\dimexpr\textwidth-#2-2\tabcolsep\relax}}}}
\colorlet{tblbandA}{rowgray}            
\definecolor{tblbandB}{HTML}{E8EAF5}   
\DeclareRobustCommand{\tblswatch}[2]{\begingroup\setlength{\fboxsep}{1.5pt}\vphantom{#2}\smash{\colorbox{#1}{#2}}\endgroup}
\DeclareRobustCommand{\lightgray}[1]{\tblswatch{tblbandA}{#1}}
\DeclareRobustCommand{\lightpurple}[1]{\tblswatch{tblbandD}{#1}}
\newcommand{\tblgroupgap}{\noalign{\vskip 3pt}}
\newcommand{\tblspanrules}{\cmidrule(lr){4-6}\cmidrule(l){7-7}}   
\definecolor{tblbandC}{HTML}{E3F1F1}   
\definecolor{tblbandD}{HTML}{F9FBE9}   

\definecolor{stepbadgecolor}{HTML}{2F3A4F}
\DeclareRobustCommand{\stepbadge}[1]{\textcolor{stepbadgecolor}{\ding{\numexpr181+#1\relax}}}

\definecolor{elemcolor}{HTML}{B5532F}
\newcounter{elem}
\renewcommand{\theelem}{D\arabic{elem}}
\newcommand{\elemid}[1]{\refstepcounter{elem}\label{#1}\textcolor{elemcolor}{\theelem}}
\newcommand{\elemref}[1]{\hyperref[#1]{\textcolor{elemcolor}{\ref*{#1}}}}

\copyrightyear{2027}
\acmYear{2027}
\setcopyright{cc}
\setcctype{by}
\acmConference[CHI '27]{Proceedings of the 2027 CHI Conference on Human Factors in Computing Systems}{May 10--14, 2027}{Pittsburgh, PA, USA}
\acmBooktitle{Proceedings of the 2027 CHI Conference on Human Factors in Computing Systems (CHI '27), May 10--14, 2027, Pittsburgh, PA, USA}
\acmDOI{10.1145/3856830.3876239}
\acmISBN{979-8-4007-3071-9/2027/05}

\begin{document}


\title{SEEN: A Student-Directed System for Multipurpose Exploration of Longitudinal Peer Data}


\author{Han Zhang}

\orcid{0000-0002-1377-1168}
\affiliation{%
  \institution{University of Chicago}
  \city{Chicago}
  \state{Illinois}
  \country{USA}
}
\email{micohan@uchicago.edu}

\author{Dong Whi Yoo}

\orcid{0000-0003-2738-1096}
\affiliation{%
  \institution{Indiana University Indianapolis}
  \city{Indianapolis}
  \state{Indiana}
  \country{USA}
}
\email{dy22@iu.edu}

\author{Alex Kale}

\orcid{0000-0001-7668-2800}
\affiliation{%
  \institution{University of Chicago}
  \city{Chicago}
  \state{Illinois}
  \country{USA}
}
\email{kalea@uchicago.edu}

\author{Mina Lee}

\orcid{0000-0002-0428-4720}
\affiliation{%
  \institution{University of Chicago}
  \city{Chicago}
  \state{Illinois}
  \country{USA}
}
\email{mnlee@uchicago.edu}

\renewcommand{\shortauthors}{Zhang \etal}



\begin{abstract}

College students judge themselves against partial impressions of peers, which can distort perceived norms and contribute to distress. Longitudinal student-life datasets offer a broader view but rarely reach students, \revision{and existing} peer-data systems \revision{usually fix the group or purpose in advance}. \revision{Informed by} formative interviews with 11 students, \revision{we built} SEEN, a system \revision{for contextualizing college experiences by} exploring \revision{six years of} behavioral, wellbeing, and academic data from \revision{745 students}. \revision{SEEN separates \emph{whom} students compare with, a reference group they construct and revise, from \emph{why} they compare, offering} where-I-stand, role-model, \revision{and} solidarity \revision{views of the same group}. In an exploratory study with 18 students, participants revised questions and \revision{groups together as they explored}. \revision{Seventeen felt better about their situation, and eleven judged their prior sense of where they stood somewhat inaccurate. Yet they wanted finer detail and questioned some inferred measures. We derive design implications for future peer-data systems.}

\end{abstract}




\begin{teaserfigure}
    \centering
    \includegraphics[width=\textwidth]{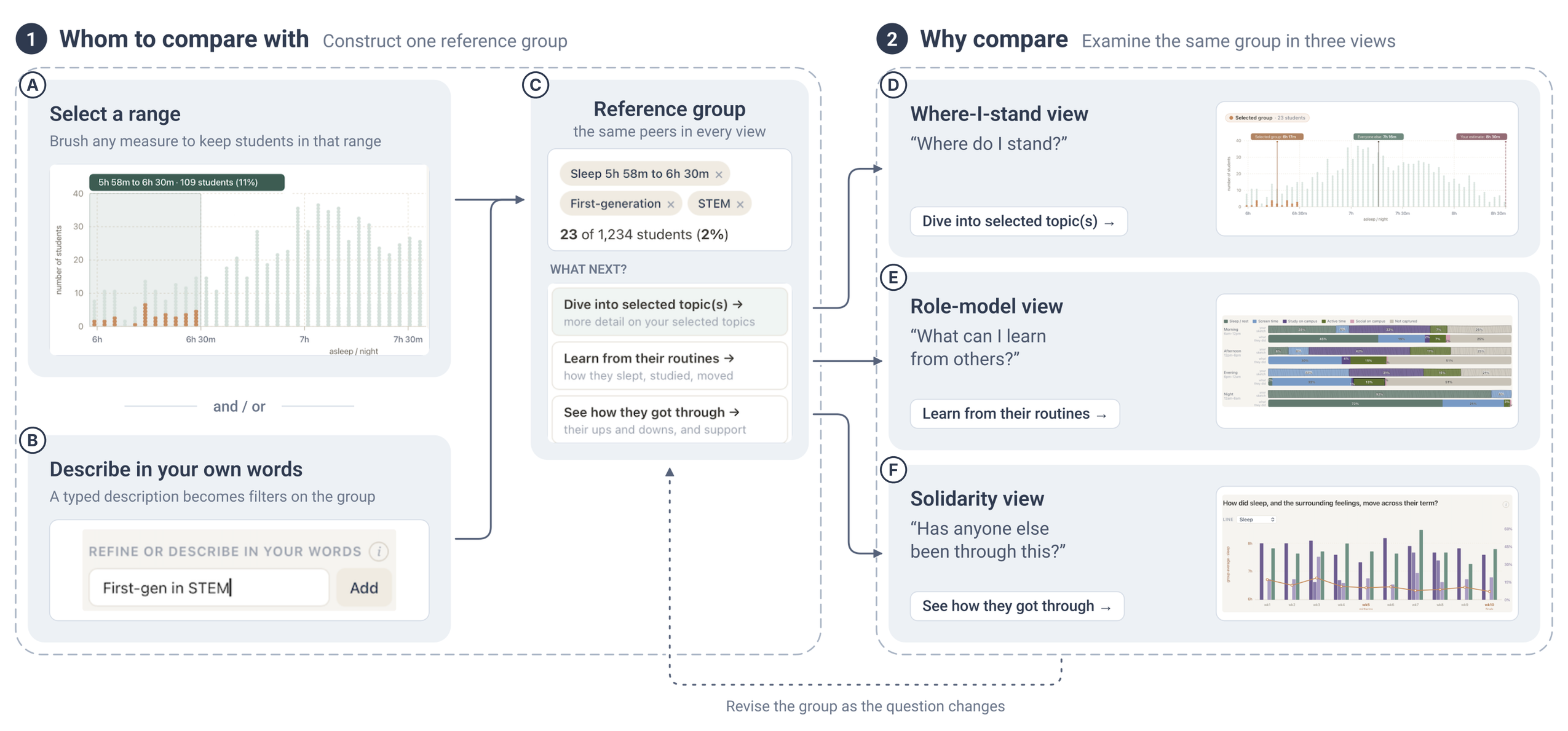}
    \caption{\revision{\textbf{\system{} is a student-directed system for exploring longitudinal peer data on college life to support self-evaluation, self-improvement, and solidarity.}
It separates \emph{whom} students compare themselves with~(\stepbadge{1}) from \emph{why} they compare~(\stepbadge{2}). Students construct and revise their reference group by (A) selecting ranges on one or more measures or (B) describing peers in their own words. (C) The same reference group carries across all three views. (D) The \emph{where-I-stand} view compares the selected group with all other students in the dataset. (E) The \emph{role-model} view summarizes the group's daily routines. (F) The \emph{solidarity} view shows how the group's behavior, mental wellbeing, and coping strategies vary over a selected term.}}
    \label{fig:teaser}
    \Description{Conceptual overview of SEEN as a left-to-right flow in two steps, each enclosed in a dashed box, with six panels lettered A to F. Step 1, Whom to compare with, shows two ways to construct a reference group: selecting a range in a distribution of sleep duration, and typing a description such as first-generation students in STEM. Both lead by arrows to a central Reference group panel that shows three filter chips, a count of 23 of 1,234 students, and three buttons under the heading What next. Step 2, Why compare, shows one arrow from each button to its view of the same group: the where-I-stand view with a distribution comparing the group with everyone else, the role-model view with stacked bars of daily routines, and the solidarity view with a chart of sleep and feelings across the weeks of a term. Each view is shown with its guiding question and its label in the interface. A dashed arrow returns from the views to the reference group, labeled revise the group as the question changes.}
\end{teaserfigure}

\maketitle

\section{Introduction}

\looseness=-1
College students often look to peers to judge how they are doing, from everyday habits such as sleep to academic performance~\cite{robbins2015social,gibbons2000does}. Yet the peers they observe provide only a limited view of college life. Friends and roommates represent a small portion of the student population~\cite{galesic2012social}, while social media often makes successes more visible than difficulties~\cite{chou2012they,jordan2011misery}. These impressions can lead students to overestimate how well others are doing and misjudge how typical their own experiences are~\cite{jordan2011misery,prentice1993pluralistic}, contributing to distress and uncertainty about belonging~\cite{jordan2011misery,walton2007question}. Longitudinal student-life datasets offer a broader perspective. Combining passive sensing (e.g., smartphones, wearables),  self-reports, and academic records, these datasets capture students' daily behaviors, wellbeing, and academic performance~\cite{xu2022globem,nepal2024capturing,wang2014studentlife}. Although researchers have primarily used these datasets to study student behavior and outcomes~\cite{xu2023globem,wang2015smartgpa,wang2018tracking}, making them accessible to students could reveal less-visible aspects of peer life and help contextualize their own experiences.

Personal informatics systems have used peer or population data to help people contextualize their behaviors and experiences~\cite{feustelPeopleMeDesigning2018,puussaar2017enhancing}. \revision{In most of these systems, however, the system decides who the peers are, what the comparison is for, or both. Some compare users against} fixed benchmarks, rankings, or higher-performing peers to motivate \emph{self-improvement}~\cite{van2025unhealthy,arigo2020social,neighbors2004targeting}. \revision{Others show users' data beside aggregated cohort data~\cite{feustelPeopleMeDesigning2018}, or retrieve similar individuals to inform a single decision~\cite{du2017finding}}. \revision{In each case, the purpose is set in advance, yet} social comparison research \revision{describes more than one. Besides self-improvement, people compare for} \emph{self-evaluation} and \revision{to} seek affiliation with others facing similar difficulties, which we describe here as seeking \emph{solidarity}~\cite{wood1989theory,taylor1989social}. Our formative interviews with 11 undergraduate students reflected \revision{all three} purposes. Participants wanted to understand where they stood, learn from others, and recognize shared experiences. \revision{Which peers were relevant depended on the purpose, and participants pointed to}  academic, socioeconomic, and other situational attributes. They also worried that unwanted comparisons could intensify existing pressures. 

These findings motivated a system that gives students control over what they explore, whom they compare with, and how they examine peer data. Visualization can support these choices. Brushing and filtering let users construct and revise population subgroups~\cite{gleicher2011visual,shneiderman1994dynamic}, while expectation elicitation surfaces prior beliefs before data are revealed~\cite{kimExplainingGapVisualizing2017,aisch2015you}. \revision{They} support sensemaking as people examine and interpret data~\cite{pirolli2005sensemaking,6875967}. Less \revision{well} understood is how students' questions about college life, peers \revision{of interest}, and interpretations of peer data develop together when neither the comparison question nor the peer group is fixed in advance.

We introduce \textbf{\system{}} (\textbf{\underline{S}}tudent \textbf{\underline{E}}xperiences through \textbf{\underline{E}}xploration and \textbf{\underline{N}}avigation), a student-directed system for exploring longitudinal peer data collected from \revision{745 undergraduates (1,234 student-terms)} between 2018 and 2023~\cite{xu2022globem,zhang2026uwexp}. Informed by the formative study, \system{} separates the construction of a \emph{reference group}---the set of peers a student chooses to examine \revision{(Figure~\ref{fig:teaser}, \stepbadge{1})}---from view selection. Students \revision{examine one group} through three views for different comparison purposes \revision{(Figure~\ref{fig:teaser}, \stepbadge{2})}: a \textit{where-I-stand} view presenting population distributions for self-evaluation; a \textit{role-model} view presenting group-level routines inferred from sensing data for self-improvement; and a \textit{solidarity} view presenting peers' stress, stressors, and coping across a term. \revision{The same group carries across all three views and can be revised as} questions evolve. \revision{During exploration, students do not upload or connect their own data. They enter only optional estimates and a sketch of a typical weekday, and may begin with or without a question in mind}. To investigate \revision{whether \system{} provides useful information, supports data exploration, and benefits students, we ask three research questions (RQs):}

\begin{enumerate}
    \item[\textbf{RQ1.}] What information \revision{and data representations in \system{} do students find valuable,} and what context \revision{is} missing?
    \item[\textbf{RQ2.}] How do students formulate comparison purposes, construct reference groups, and make sense of the peer data?
    \item[\textbf{RQ3.}] \revision{What do students take away from} exploring six years of longitudinal data \revision{about their peers through \system{}}?
\end{enumerate}

We examined these questions through an exploratory study with 18 students \revision{at} two institutions. Participants valued access to less-visible aspects of peer life (e.g., academic outcomes, stress, coping strategies), while also identifying missing information such as course credits and extracurricular activities. They also questioned whether some inferred measures, particularly study time, reflected \revision{college students'} lived experiences. Their questions and reference groups developed together during exploration. Encountering data sometimes generated new questions, and revising groups became part of the inquiry. Participants reconsidered the standards they judged themselves \revision{by, with 11 of 18 rating their prior sense of where they stood as somewhat inaccurate, and 17 of 18 reported feeling better about their situation.} Learning from others, the most common initial goal \revision{(14 of 18), drew mixed reactions.} Only 8 of 18 later selected the \revision{role-model} view as useful\revision{, and others found} peers' daily patterns too coarse to guide their own routines. We argue that reassurance and reconsideration can be meaningful outcomes beyond behavior change, \revision{and assess which of \system{}'s design choices the study supports.} In summary, we contribute:
\begin{enumerate}
    \item \emph{SEEN}\footnote{\url{https://seen-project.github.io}}, a student-directed system for exploring longitudinal peer data \revision{on college life} that separates \revision{\emph{whom} students compare themselves with (a reference group they build and revise as they explore) from \emph{why} they compare (three views for} self-evaluation, self-improvement, and solidarity\revision{)}.
    \item An \emph{empirical account} of how students develop comparison questions and reference groups \revision{together} during exploration. \revision{It shows how} exploring peer data can help them reconsider their reference points, recognize shared experiences, and assess whether change is needed. \revision{From this account, we draw four design implications for future peer-data systems.}
\end{enumerate}
\section{Background and Related Work}
\label{sec:related_work}

We draw on social comparison theory, longitudinal student \revision{data} and personal informatics, and visualization to study how \revision{exploring peer data can help students contextualize their experiences}. 

\subsection{Social Comparison Purposes and Relevant Peers}
\label{subsec:related_work-social_comparison}

Social comparison serves different functions. \emph{Self-evaluation} uses others as a standard for judging one's own standing, while \emph{self-improvement} directs attention toward people whose behavior or outcomes may offer useful guidance~\cite{festinger1954theory,wood1989theory}. Under uncertainty or threat, people may also seek information or contact from others with similar experiences rather than simply ranking themselves against them~\cite{taylor1989social}. We use \emph{seeking solidarity} to describe this latter use. These functions differ in what people need from a comparison: evaluation requires an informative standard, improvement depends on examples that appear relevant and attainable, and solidarity depends on recognizing shared experience~\cite{lewis2006social,lockwood1997superstars,thoits2011mechanisms,barta2023similar}.

Who provides an informative comparison is similarly contextual. Social comparison research has long emphasized similarity, particularly on dimensions related to the judgment being made~\cite{goethals1977social,miller1982role,wheeler1982related}. Yet similarity is not a single or context-independent property. A peer informative for evaluating academic performance may differ from one useful for learning a routine or understanding a stressful experience. Which attributes make another person relevant depends on the inference being made. Social comparison theory establishes the importance of related attributes, but leaves open how people determine which attributes matter in a particular context.

Comparison outcomes further depend on how people interpret their relationship to the comparison target. The same comparison can reassure one person while discouraging another~\cite{buunk1990affective}. Upward comparison can motivate when the target appears attainable but discourage when the gap feels unreachable~\cite{collins1996better,lockwood1997superstars,mussweiler2003comparison}. How people explain that gap also matters: attributing it to circumstances can carry different emotional and motivational consequences from attributing it to one's own ability~\cite{weiner1985attributional}.  This literature suggests that comparison purpose shapes, but does not uniquely determine, peer relevance or interpretation. Our study examines how students work through these relationships when they can construct and revisit comparisons \revision{rather than receiving ones fixed in advance}.

\subsection{Longitudinal Student Data and Peer Comparison in Personal Informatics}\label{subsec:related_work-wellbeing_data}

Longitudinal student life research has produced unusually rich records of behavior and experience. Studies such as GLOBEM, StudentLife, and related work have followed students over extended periods~\cite{wang2014studentlife,xu2022globem,nepal2024capturing}. These datasets combine passively sensed measures, such as screen time, call activity, and step counts, to characterize students' daily routines and behaviors. They also include frequent self-reports of subjective experiences, including stress, mood, loneliness, coping strategies, and experiences of unfair treatment, capturing aspects of college life that are hard to observe through sensing alone. Academic records add outcomes such as GPA and course load. These data have primarily been used to characterize student behavior~\cite{xu2023globem}, model wellbeing and mental-health outcomes such as depressive symptoms~\cite{wang2018tracking,huckins2020mental,zhang2022impact}, understand or predict academic performance~\cite{wang2015smartgpa,zhang2025towards}, and examine relationships between behavioral and psychological measures~\cite{dasilva2019correlates,qirtas2023relationship}. 

Returning such data to students connects to a long line of work in personal informatics, which uses personal data to support awareness, reflection, and behavior change~\cite{li2010stage}. Some systems place personal records alongside peer or population information, as a social reference to interpret otherwise abstract measures~\cite{feustelPeopleMeDesigning2018,puussaar2017enhancing}. In many systems, however, aspects of the comparison---such as the behavior of interest, comparison population, or intended outcome---are set by the application. Normative-feedback systems often compare users against predefined benchmarks, while behavior-change systems  foreground rankings or better-performing others to encourage self-improvement~\cite{van2025unhealthy,arigo2020social,neighbors2004targeting}. These systems show the value of peer information but begin from a specified comparison task.

Prior personal informatics systems have also supported comparison with peer groups defined by shared characteristics, helping users interpret their data in a broader social context~\cite{feustelPeopleMeDesigning2018,puussaar2017enhancing}. \revision{\textit{People Like Me} places personal data beside aggregate data for system-defined cohorts~\cite{feustelPeopleMeDesigning2018}, and Puussaar et al. studied shared sensemaking of self-tracker data~\cite{puussaar2017enhancing}. PeerFinder retrieves records similar to a seed record~\cite{du2017finding}, while OmniTrack gives people control over \emph{what} to track, not whom to compare with~\cite{kim2017omnitrack}.} 
\revision{\system{} differs in three ways. First, students} construct and revise the \revision{reference group themselves, whereas prior systems fix the group or retrieve people similar to one record. Second, students} examine the same group for different comparison purposes. \revision{Third, the peer data span six years and need no data from the student.} Both the reference group and the intended use of peer evidence become part of the interaction, \revision{so students can pursue questions that a predefined benchmark or cohort does not answer.}  We study how students make these choices when the comparison question is not fixed in advance. 


\begin{table*}[t]
\caption{\textbf{Formative study participant demographics and screening characteristics.} Tracking: S~=~smartphone; C~=~computer; W~=~wearable. Concerns: A~=~academic performance; B~=~belonging/support; M~=~motivation/focus; T~=~time management/workload; WB~=~wellbeing; N~=~none. CH~=~chronic health concern; PNR~=~prefer not to respond.}
\label{tab:formative-demographics}

\Description{Table of 11 formative-study participants showing year in school, gender, first-generation status, disability status, major category, tracking devices, and current concerns. Participants were second- through fourth-year students. The sample included six women, three men, and two non-binary participants; four were first-generation students. Eight had computing-related majors and three had non-computing majors. All used smartphones for tracking, with some also using computers or wearable devices. Reported concerns included academics, belonging, motivation, time management, and wellbeing.}

\centering
\small
\renewcommand{\arraystretch}{1.23}
\setlength{\tabcolsep}{4pt}

\begin{tabular}{
@{}
L{0.07\textwidth}
L{0.08\textwidth}
L{0.11\textwidth}
L{0.10\textwidth}
L{0.11\textwidth}
L{0.14\textwidth}
L{0.10\textwidth}
p{\dimexpr0.29\textwidth-14\tabcolsep\relax}
@{}
}
\toprule
\textbf{PID} &
\textbf{Year} &
\textbf{Gender} &
\textbf{First-gen} &
\textbf{Disability} &
\textbf{Major} &
\textbf{Tracking} &
\textbf{Current Concerns} \\
\midrule
\rowcolor{rowgray}FU1-1  & Second & Woman      & No       & No  & Computing     & S       & T \\
FU1-2  & Second & Woman      & Yes      & No  & Non-computing & S, C    & M, T \\
\rowcolor{rowgray}FU1-3  & Second & Woman      & No       & No  & Non-computing & S, C    & A, T \\
FU1-4  & Fourth & Non-binary & Yes      & PNR & Computing     & S       & A, WB, M, T \\
\rowcolor{rowgray}FU1-5  & Third  & Man        & Not sure & No  & Computing     & S       & WB \\
FU1-6  & Third  & Non-binary & Yes      & CH  & Computing     & S       & A, M, T \\
\rowcolor{rowgray}FU1-7  & Second & Woman      & No       & No  & Computing     & S, C    & N \\
FU1-8  & Second & Man        & No       & No  & Non-computing & S, C, W & A, WB, M, B, T \\
\rowcolor{rowgray}FU1-9  & Third  & Woman      & No       & No  & Computing     & S, W    & WB, T \\
FU1-10 & Third  & Man        & Yes      & No  & Computing     & S, C, W & A, WB, M, B \\
\rowcolor{rowgray}FU1-11 & Fourth & Woman      & No       & No  & Computing     & S       & WB, T \\
\bottomrule
\end{tabular}

\end{table*}

\subsection{Visualization for Comparison and Reflection, and LLM-Based Alternatives}
\label{subsec:related_work-vis_techniques}

Visualization research provides mechanisms for several parts of peer comparison. Expectation elicitation asks users to externalize what they believe before seeing data, making discrepancies between prior expectations and observed evidence available for reflection~\cite{kimExplainingGapVisualizing2017,aisch2015you}. This matters when beliefs about what is ``normal'' are based on a limited social sample. Interactive visualization also lets users construct and inspect population subsets. Brushing, filtering, and dynamic queries support exploration of different groups within a population~\cite{gleicher2011visual,shneiderman1994dynamic}. In our setting, these interactions also serve a social-comparison function. Selecting a subset determines whose experiences become the reference group. Visualization can therefore make reference-group construction explicit and revisable rather than treating the comparison population as fixed. \revision{Two of \system{}'s views also have precedents in data journalism, the role-model view's routine timeline in time-use graphics~\cite{yau2015timeuse,yau2015dayinlife,andrews2014creative} and the where-I-stand view's estimate-before-reveal in ``You Draw It''~\cite{aisch2015you}, which both present authored narratives about fixed populations.}

Visualization also shapes what users can reasonably infer from peer evidence. Uncertainty and provenance techniques can help users assess surprising results and understand their basis~\cite{sacha2015role,kim2019bayesian}, while narrative and affective visualization show that representation can shape how evidence is interpreted and experienced~\cite{segel2010narrative,lee2022affective}. This is particularly important for longitudinal peer data because the same underlying evidence may serve as a population benchmark, an example of others' routines, or evidence of shared experience depending on the comparison purpose. These uses invite different inferences and require different representations, levels of detail, and contextual information. These mechanisms are typically studied as separate interaction or representation problems. We \revision{examine how they are} coordinated when users \revision{decide what} to learn, which peers are relevant, and what evidence is sufficient \revision{for each purpose}.

\revision{Conversational assistants built on large language models (LLMs) are an alternative to visual exploration. They can answer open-ended questions about personal sensing data~\cite{merrill2026transforming} and generate charts from natural language requests~\cite{shen2023towards,dibia2023lida}, and recent systems pair them with interactive visualization, for example to build and refine causal models~\cite{zhang2025causalchat}. We build on interactive visualization for two reasons. First, it lets people notice patterns before they have a question and refine their questions and selections as they look~\cite{card1999readings,pirolli2005sensemaking,battle2023exactly}, which matters when students do not yet know what to ask. Second, even when a model is grounded in a dataset, generated text can state things the data do not support~\cite{ji2023survey}, a particular risk when the data concern wellbeing. \system{} uses language narrowly. Students can describe a group in their own words, which fixed rules map to predefined dataset attributes, and summaries are fixed, proofread LLM-generated templates filled with the group's statistics. No LLM runs during use, and every value is computed from the data.}
\section{Designing \system{}}

To design \system{}, we first \revision{present} a formative \revision{interview} study \revision{of how students} might use longitudinal behavioral and wellbeing data to make sense of their college experiences and compare themselves with peers. We \revision{combine its findings} with prior work to derive four design considerations \revision{(DC1-DC4), and then detail the} hand-drawn prototypes \revision{we used as} reasoning artifacts to explore how these considerations could take form in an interactive system. 

\subsection{Formative Study}\label{subsec:design_process-formative_study_methods}

We conducted semi-structured interviews \revision{of 43--73 minutes (median 53)} with 11 undergraduates to understand their college experiences, interpretations of behavioral data, and perspectives on seeing data from peers. Participants first reflected on periods when college was going well or felt difficult, including changes in routines, wellbeing, and academics. We then introduced eight types of passively collected behavioral data available to us (sleep, physical activity, screen time, Bluetooth use, phone call logs, mobility, time at different places, and battery usage) without showing data or interface mockups. We asked which measures seemed useful, difficult to interpret, and how they should be presented. Peer comparison was introduced only in the final part, when we asked what participants might want to learn from peers, whom they would consider relevant, and what concerns they had. This ordering allowed participants to reason about peer data in relation to experiences they had already described rather than beginning from a comparison framing.

We recruited through student Slack channels at a private U.S. university. Participants were second- through fourth-year undergraduates across several majors, mostly computing-related. The sample included six women, three men, and two non-binary students; four identified as first-generation students. Most had prior experience tracking behaviors such as sleep, physical activity, or screen time. Full characteristics are reported in Table~\ref{tab:formative-demographics}. Participants received a \$24 Amazon gift card, and the study was IRB-approved. \revision{Because eight of the 11 had computing-related majors, most had tracking experience, and all attended one university, the preferences below describe this sample (interview guide in Appendix~\ref{app:formative_guide}).}

One researcher reviewed and coded the transcripts and developed the initial themes. A second researcher independently reviewed the themes and coding, with disagreements resolved through discussion. Because the interviewer also designed the system, some questions included examples, follow-up prompts, \revision{or design ideas}. We therefore give greater weight to ideas raised spontaneously and mark findings that depended on more specific prompts as \emph{probed}. \revision{Content that only followed the interviewer's suggestion is excluded from the counts below.} One participant asked that their words not be quoted directly; we paraphrase their responses throughout.

\subsection{Formative Findings and Design Considerations}

The interviews showed how different comparison purposes, notions of peer relevance, and concerns about longitudinal data shaped what students wanted from a system \revision{that returns peer data}. \revision{For each design consideration, we first report what participants said, followed by our interpretation and the design decision.}

\vspace{1mm}
\noindent\textbf{DC1. Match evidence and representation to the comparison question.} Participants envisioned several uses for peer data. Ten of 11 discussed learning from students who appeared to be doing better or had already achieved an outcome they cared about. FU1-11, for example, wanted to see peers who had ``\emph{already reached the level that I want to be at.}'' Eight of 11 discussed using peer data to locate themselves relative to others. FU1-1 hoped to see ``\emph{where I stand in, like, the general population.}'' Five discussed reassurance from seeing that others had experienced similar difficulties. FU1-3 expected that seeing ``\emph{others are, like, struggling as well with what they want to do}'' could mean ``\emph{you won't feel, like, as bad about it.}'' These purposes were not mutually exclusive: the same participant could seek a benchmark for one concern and examples to learn from for another. \revision{We read these wants as the self-improvement, self-evaluation, and affiliation motives of social comparison~\cite{wood1989theory,taylor1989social}.} This suggests that a peer-data system should support distinct forms of evidence for self-evaluation, learning from peers, and solidarity rather than treating all peer comparison as a single task.

\vspace{1mm}
\noindent\textbf{DC2. Separate reference-group construction from comparison purpose.}
Participants wanted to determine for themselves which peers were relevant to a comparison. They identified characteristics including institution, major, year in college, academic workload, age, health circumstances, and socioeconomic background. Some participants questioned demographic similarity as a sufficient basis for comparison \revision{(FU1-7, FU1-8, FU1-9)}, while others considered \revision{demographics} relevant when they shaped the experience they wanted to understand \revision{(e.g., FU1-6, FU1-10). Participants also described the peers they resembled and the peers they wanted to learn from as different people. FU1-9, for example, considered peers they admired more relevant than those from the same university.} These responses did not point to a single definition of ``people like me.'' \revision{The attributes that made a peer relevant changed with what the participant wanted from the comparison, so deciding \emph{who} is relevant and deciding \emph{what to learn} from them are two choices.} \revision{We therefore concluded} that a peer-data system should make the current reference group explicit and allow students to construct and revise the group independently of the comparison purpose, rather than relying on a single fixed notion of similarity.

\vspace{1mm}
\noindent\textbf{DC3. Make comparison exposure controllable and affect-sensitive.}
Although participants saw value in peer comparison, 10 of 11 also worried that it could add pressure to an already demanding college environment. FU1-3 described comparison as a potential ``\emph{double-edged sword},'' while FU1-5 discussed the pressure of being surrounded by students who appeared exceptionally accomplished. Most participants did not want comparison removed altogether; instead, nine wanted control over which measures or comparisons they encountered. FU1-6, for example, noted that seeing their screen time might itself be stressful. This suggests that a peer-data system should let people choose which topics and comparisons they encounter rather than exposing every available comparison by default, while considering how the presentation of peer evidence may either support or undermine the purpose of the comparison.

\vspace{1mm}
\noindent\textbf{DC4. Prioritize interpretable measures and support overview-to-detail exploration.}
Participants more readily connected measures such as sleep, screen time, and physical activity to their everyday experience, while lower-level sensing signals such as Bluetooth and battery data were harder to interpret. They also raised information beyond the behavioral measures introduced in the interviews, including mental health, academic performance, diet, career experiences, and substance use. These responses suggested that behavioral measures become more meaningful when they can be understood in relation to broader aspects of college life, \revision{which is our own reading rather than a request that participants made}.

Participants also preferred to begin with a summary and inspect more detail when something attracted their attention, consistent with the ``overview first, then details on demand'' pattern in exploratory visualization~\cite{shneiderman2003eyes}. They expressed interest in multiple temporal scales, from term-level trends to weeks and individual days. Some also wanted to examine time-of-day patterns, although this representation was directly probed during the interviews. This suggests that a peer-data system should prioritize measures with recognizable everyday interpretations, provide a manageable overview first, and preserve access to more detailed temporal and contextual information when it is needed.

\vspace{1mm}
\noindent\textbf{Peer data complemented rather than replaced personal longitudinal data.} Participants distinguished what they hoped to learn from peers from what they would want from their own longitudinal records. They saw peer data as useful for understanding norms, learning about others, and recognizing shared experiences. When directly asked about evaluating changes in their own behavior, however, most (10 of 11, with FU1-8 raising the point unprompted) preferred their personal longitudinal history. FU1-11 similarly described peer data as ``\emph{nice to have}'' but questioned whether aggregated peer data would provide ``\emph{actionable insight}'' into their behavioral changes. \revision{Our study does not} examine how the two might work together, \revision{but} these responses suggest that peer data \revision{is most useful as} social context for reflection, rather than replacing their personal longitudinal data for tracking within-person change.

\begin{figure*}[t]
    \centering

    \begin{minipage}[t]{0.24\textwidth}
        \centering
        \includegraphics[width=\linewidth]{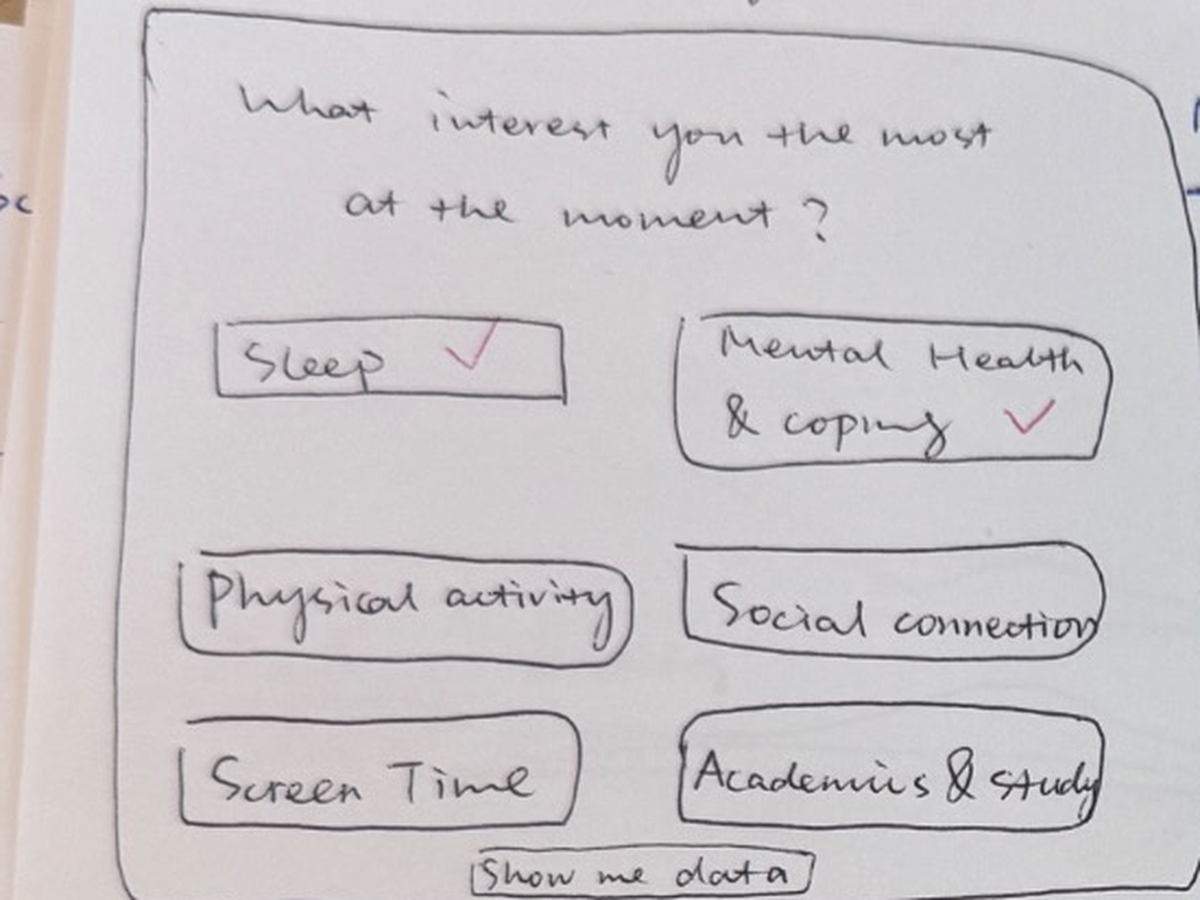}
        \vspace{-1mm}  
        
        \footnotesize\textbf{(a) Topic selection}
        \label{fig:proto-topic}
    \end{minipage}
    \hfill
    \begin{minipage}[t]{0.24\textwidth}
        \centering
        \includegraphics[width=\linewidth]{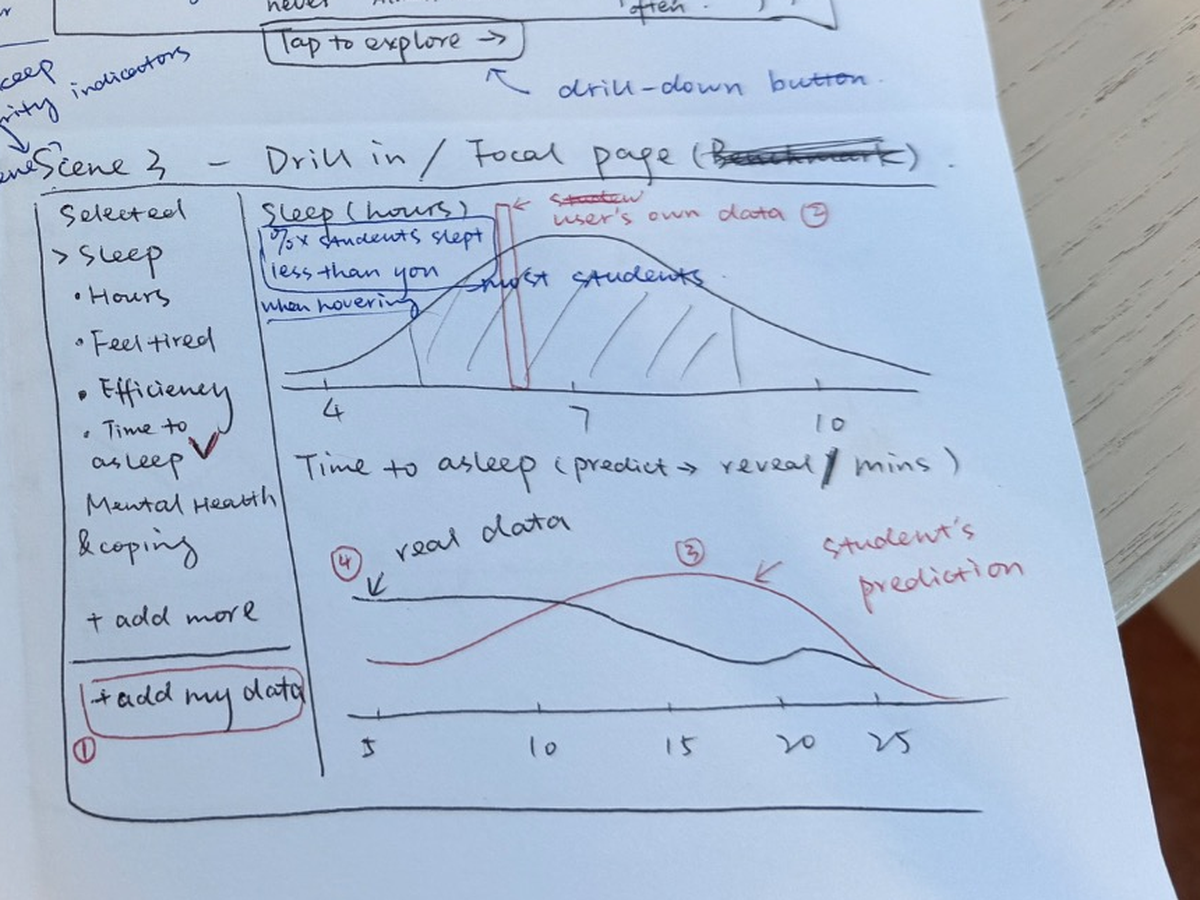}
        \vspace{-1mm}
        
        \footnotesize\textbf{(b) Where-I-stand}
        \label{fig:proto-benchmark}
    \end{minipage}
    \hfill
    \begin{minipage}[t]{0.24\textwidth}
        \centering
        \includegraphics[width=\linewidth]{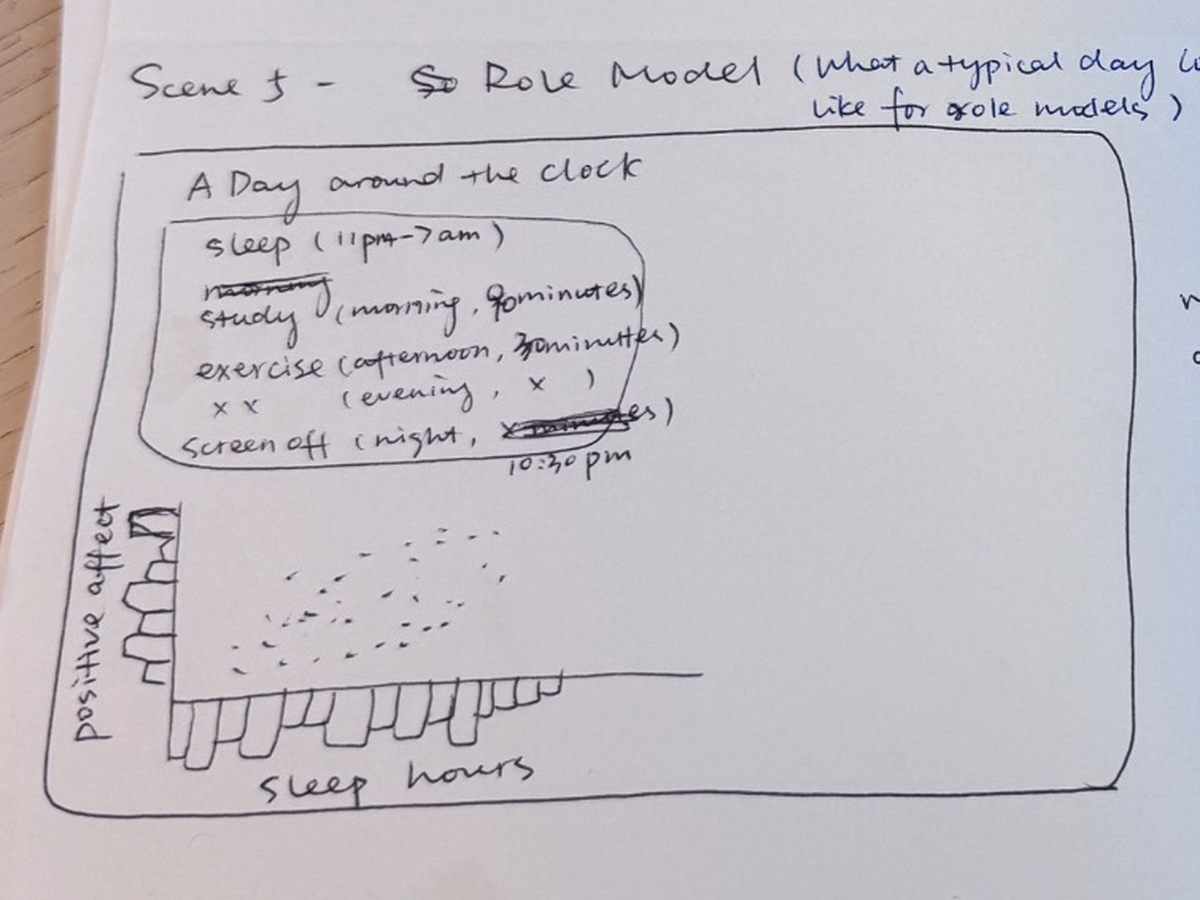}
        \vspace{-1mm}

        \footnotesize\textbf{(c) Role-model}
        \label{fig:proto-rolemodel}
    \end{minipage}
    \hfill
    \begin{minipage}[t]{0.24\textwidth}
        \centering
        \includegraphics[width=\linewidth]{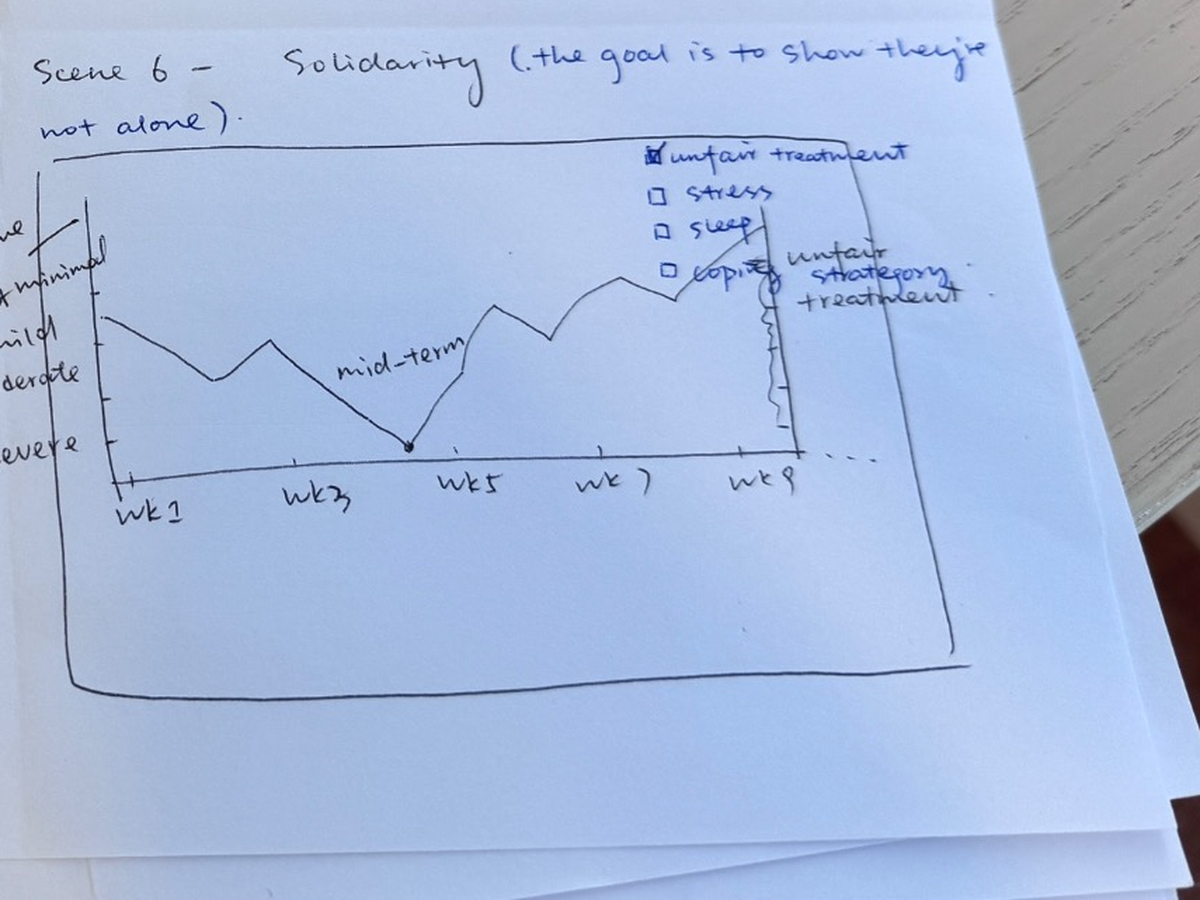}
        \vspace{-1mm}

        \footnotesize\textbf{(d) Solidarity}
        \label{fig:proto-solidarity}
    \end{minipage}
    \caption{
    \textbf{Early interface concepts explored before implementing \system{}.} (a) Students first choose aspects of college life to explore. The sketches then considered different information for different comparison questions: (b) distributions for understanding where one stands, (c) routines for learning from peers, and (d) longitudinal trajectories for seeing shared experiences over time.
    }
    \label{fig:early-sketches}
    \Description{Four hand-drawn interface sketches shown side by side. Panel (a), Topic selection, presents selectable categories of college life, including sleep, mental health and coping, physical activity, social connection, screen time, and academics. Panel (b), Where-I-stand, sketches a comparison view with a distribution of peer values and an indication of the student's own position. Panel (c), Role-model, sketches a daily routine view combining activities such as sleep, studying, exercise, and social activity across time. Panel (d), Solidarity, sketches a longitudinal line chart showing how an experience such as stress changes across multiple weeks, with annotations for related stressors or experiences. Together, the sketches illustrate early concepts for supporting self-evaluation, learning from peers, and recognizing shared experiences before the implementation of SEEN.}
\end{figure*}

\begin{table*}[b] 
\centering
\small
\caption{\textbf{Design choices in \system{}.} Each row gives a design choice, where it applies, why we made it, its origin, and whether the evaluation supported it. ``Yes'' means the choice worked as intended in use, as the study did not compare alternatives.}
\label{tab:sketch_to_build}
\Description{Table with six columns: ID, design choice, the view it applies to, the reason for it, its origin, and whether the evaluation supported it. D1: start from six topics, not the full dataset; onboarding; kept from the prototype; supported. D2: ask for students' estimates before showing peer data; onboarding; revised from the prototype; partly supported. D3: pick peers first, then choose how to look at them; all views; revised from the prototype; supported. D4: show one measure at a time as a distribution; overview and where-I-stand view; kept from the prototype; supported. D5: toggle between everyone and the middle 90 percent; overview; added while building; supported. D6: compare the group with others on finer measures; where-I-stand view; added while building; partly supported. D7: ask students to sketch their day first; role-model view; revised from the prototype; partly supported. D8: show shared struggle in steps, without comparison; solidarity view; revised from the prototype; supported. D9: show who is in the group and related measures; all views; added while building; partly supported. D10: open tours automatically, with live demonstrations; all views; changed after session 4; supported. D11: let students save figures for a final reflection; all views; added while building; not supported.}
\tblzebra\renewcommand{\arraystretch}{1.5}\setlength{\tabcolsep}{4pt}
\begin{tabular}{@{}l@{\hspace{6pt}}B{0.24\textwidth}L{0.108\textwidth}L{0.33\textwidth}L{0.135\textwidth}L{0.085\textwidth}@{}}
\toprule
\textbf{\#} & \textbf{Design choice} & \textbf{Applies to} & \textbf{Why} & \textbf{Origin} & \textbf{Supported} \\
\midrule
\rowcolor{rowgray}\elemid{el:entry} & Start from six topics, not the full dataset & Onboarding & Topics decide what students see first (DC3, DC4) & Prototype (Fig.~\ref{fig:early-sketches}a), kept & Yes \\\tblsep
\elemid{el:elicitation} & Ask for students' estimates before showing peer data & Onboarding & Estimating first engages students~\cite{kimExplainingGapVisualizing2017}, and asking once limits the burden & Prototype (Fig.~\ref{fig:early-sketches}b), revised & Partly \\\tblsep
\rowcolor{rowgray}\elemid{el:whowhy} & Pick peers first, then choose how to look at them & All views & The same peers can matter for several questions (DC2) & Prototype, revised & Yes \\\tblsep
\elemid{el:stand} & Show one measure at a time as a distribution & Overview, where-I-stand & Shows the range of peers without implying associations (DC1) & Prototype (Fig.~\ref{fig:early-sketches}b), kept & Yes \\\tblsep
\rowcolor{rowgray}\elemid{el:band} & Toggle between everyone and the middle 90\% & Overview & A few extreme values can compress the range where most students fall & Added while building & Yes \\\tblsep
\elemid{el:submeasures} & Compare the group with others on finer measures & Where-I-stand & A group can differ on one measure of a topic but not on another (DC4) & Added while building & Partly \\\tblsep
\rowcolor{rowgray}\elemid{el:rolemodel} & Ask students to sketch their day first & Role-model & A sketch gives students their own routine to set against the group's & Prototype (Fig.~\ref{fig:early-sketches}c), revised & Partly \\\tblsep
\elemid{el:solidarity} & Show shared struggle in steps, without comparison & Solidarity & Shows how peers struggled and coped, without ranking (DC3) & Prototype (Fig.~\ref{fig:early-sketches}d), revised & Yes \\\tblsep
\rowcolor{rowgray}\elemid{el:cues} & Show who is in the group and related measures & All views & A difference between groups may reflect who is in the group, not the behavior~\cite{armstrong2014visualizing} & Added while building & Partly \\\tblsep
\elemid{el:tours} & Open tours automatically, with live demonstrations & All views & Students missed features or did not open the tours in early sessions & Changed after session~4 & Yes \\\tblsep
\rowcolor{rowgray}\elemid{el:save} & Let students save figures for a final reflection & All views & Saved figures let students return to what stood out during exploration & Added while building & No \\
\bottomrule
\end{tabular}
\end{table*}

\subsection{Early Interface Prototypes}\label{subsec:design_process_sketches}

Before implementing \system\, we created hand-drawn prototypes (Figure~\ref{fig:early-sketches}) \revision{to explore} how students would enter the dataset, select peers, and examine those peers for different purposes. \revision{We used them as reasoning artifacts within the research team and did not evaluate them with students. The final system keeps some of these ideas and changes others. Table~\ref{tab:sketch_to_build} lists the design choices we discuss (D1--D11) and where each one came from. Students first used the system in the pilot and the evaluation sessions, where we fixed wording and usability problems between sessions (Section~\ref{subsec:study_design}).}

\vspace{1mm}
\noindent\textbf{Starting from topics students cared about.} One early prototype asked students which aspects of college life they wanted to explore. We synthesized six topics that came up most strongly in the formative study: \emph{sleep}, \emph{mental health and coping}, \emph{physical activity}, \emph{social connection}, \emph{screen time}, and \emph{academics} (Figure~\ref{fig:early-sketches}a). Rather than exposing the full dataset at once, these selections would determine what students encountered first \revision{(DC3) and keep the overview manageable~(DC4;~\elemref{el:entry})}. We also considered eliciting students' expectations~\cite{kimExplainingGapVisualizing2017} before revealing the peer data~\revision{(\elemref{el:elicitation})}. Both ideas carried into the final system as part of onboarding, \revision{which also explains what the dataset contains and where the data come from.}

\begin{figure*}[t] 
    \centering
    \captionsetup[subfloat]{justification=centering,singlelinecheck=false}
    \subfloat[Data and processing pipeline\label{fig:data_pipeline_stages}]{%
        \includegraphics[width=0.775\textwidth]{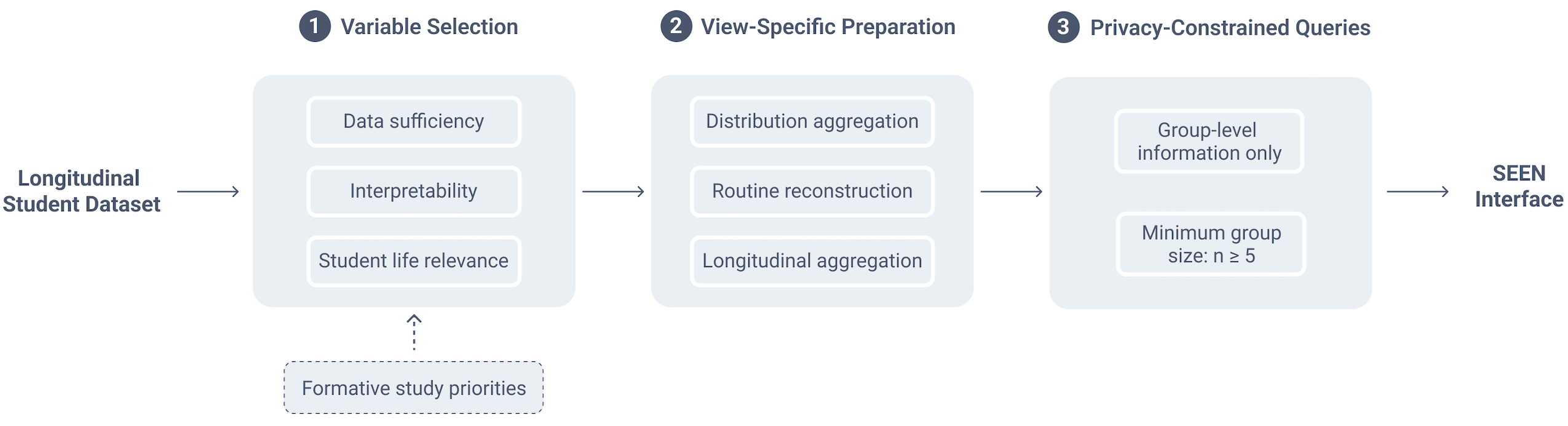}}

    \subfloat[{\revision{Worked example: study time on campus (per day) for the where-I-stand view}}\label{fig:data_pipeline_example}]{%
        \includegraphics[width=0.775\textwidth]{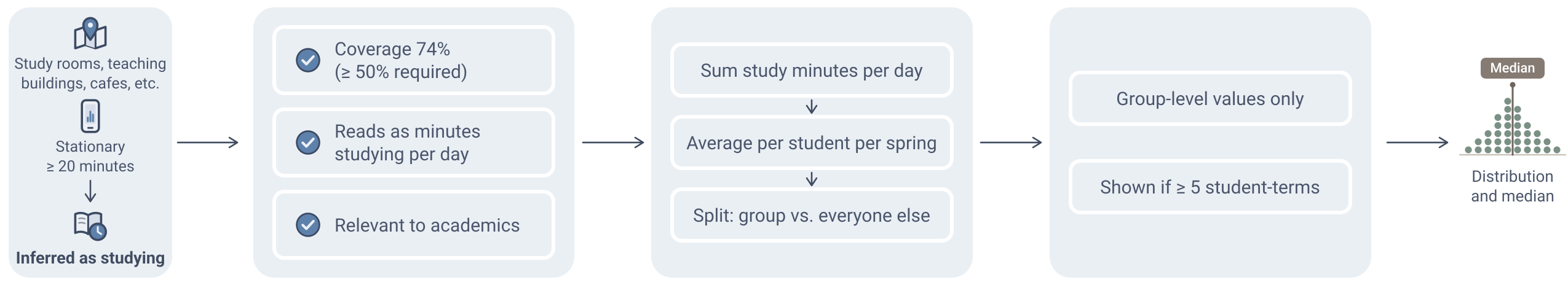}}
    \caption{\textbf{Data and processing pipeline \revision{and a worked example for the where-I-stand view}.}
    \revision{(a)} Variables are selected for data sufficiency, interpretability, and relevance to student life, informed by the formative study, and prepared for each comparison view. 
    \revision{Privacy constraints apply before data reach the interface. (b) Study time on campus through the same steps. It passed selection (74\% coverage, minutes per day, relevant to academics). Minutes are summed per day, averaged per student per term over days with data (missing days not imputed), and split by group. Values need five or more student-terms and appear as a distribution and median.}}
    \label{fig:data_pipeline}
    \Description{Two panels. Panel a is a flow diagram showing how the longitudinal student dataset is processed before being presented in SEEN. The pipeline proceeds from left to right through three stages. Stage 1, Variable Selection, filters variables based on data sufficiency, interpretability, and relevance to student life; priorities from the formative study also inform this selection. Stage 2, View-Specific Preparation, transforms selected variables through distribution aggregation, routine reconstruction, or longitudinal aggregation depending on the comparison view. Stage 3, Privacy-Constrained Queries, restricts output to group-level information and requires at least five student-terms behind every displayed value. The processed information is then passed to the SEEN interface. Panel b is a worked example that follows study time on campus through the same steps. First, a student is inferred to be studying when the phone is stationary for at least 20 minutes at a campus location such as a study room, a teaching building, or a cafe. Under Variable Selection, the measure passes three checks: coverage of 74 percent, where at least 50 percent is required; it reads as minutes studying per day; and it is relevant to academics. Under View-Specific Preparation, study minutes are summed per day, averaged per student per spring, and split into the selected group and everyone else. Under Privacy-Constrained Queries, only group-level values are returned and a value is shown only if at least five student-terms contribute. The interface then shows a distribution drawn as stacked dots, with a marker at the median.}
\end{figure*}

\vspace{1mm}
\noindent\textbf{Separating peer selection from comparison purpose.} Our earliest designs organized exploration around three comparison views: ``Average,'' ``People Like Me,'' and ``Role Model.'' As we worked through the sketches, we realized that this structure mixed two decisions. ``People like me'' described \emph{who} might be relevant, while the other concepts were closer to specifying \emph{what} one wanted to learn. The formative interviews reinforced that the same notion of similarity could matter for several questions. We therefore separated reference-group construction from the choice of comparison view \revision{(DC2; \elemref{el:whowhy})}. \revision{In the final system, a student first constructs a reference group and only then chooses how to examine it.}

\vspace{1mm}
\noindent\textbf{Exploring different comparison views.} We then sketched three ways of examining peer data, each organized around a different question. For ``\textbf{Where do I stand?}'', we developed the \emph{where-I-stand} view, using a distribution-based representation rather than reducing the population to an average or rank (Figure~\ref{fig:early-sketches}b, \revision{DC1};~\revision{\elemref{el:stand}}). The early sketch showed the range of values across students and paired the distribution with the user's prior expectation, making discrepancies between expected and observed norms visible. In the final system, we retained the distribution-based representation but moved expectation elicitation to \revision{onboarding} rather than asking students to repeatedly estimate their position across many measures, \revision{which would foreground relative standing on every chart (DC3)}.

For ``\textbf{What can I learn from others?}'', we developed the \emph{role-model} view. \revision{Early sketches explored} two alternatives. One mapped a typical daily routine for the group, showing when activities (e.g., sleep, study) occur (Figure~\ref{fig:early-sketches}c\revision{, top}). The other used scatterplots to compare behavioral and outcome variables (Figure~\ref{fig:early-sketches}c\revision{, bottom)}. We moved away from the scatterplots because \revision{viewers may infer causal relationships from visualized associations even when the evidence is correlational~\cite{xiong2019illusion}}. We \revision{kept} the routine concept in the final system, paired with \revision{the student's own sketched day~(\elemref{el:rolemodel})}. 

For ``\textbf{Has anyone else been through this?}'', we developed the \emph{solidarity} view. \revision{The early sketch showed} a longitudinal representation that brought difficult periods and subsequent experiences into view (Figure~\ref{fig:early-sketches}d). The goal was to support recognition of shared experiences without directly ranking or positioning the user against peers \revision{(DC3)}. We therefore intentionally avoided placing the user's own estimate alongside peer data in this view. \revision{\system{} keeps the sketch's order of struggle, coping, and outcomes but shows trajectory, stressors and coping, and start versus end in three separate panels~\revision{(\elemref{el:solidarity})},} avoiding the implication that struggle necessarily followed a single progression or led to a positive outcome.

\section{The SEEN System}

\subsection{Data and Processing Pipeline}
The pipeline \revision{turns the longitudinal dataset into measures comparable} across students and over time. Figure~\ref{fig:data_pipeline_stages} \revision{shows its steps, and Figure~\ref{fig:data_pipeline_example} presents a worked example that follows one measure, study time on campus, through each of these three steps.}

\begin{table*}[t]
\centering
\small
\caption{\textbf{Data used in \system{}}. Variables are grouped by the six topics shown in the interface \revision{(first six categories highlighted in \lightgray{light gray})}, followed by contextual measures and attributes used to define reference groups \revision{(the rest highlighted in \lightpurple{light yellow})}.} 
\label{tab:data_variables}
\Description{Table summarizing the data used in SEEN. The four columns report data category, included measures, data source, and temporal resolution. Six interface topics are listed. Sleep includes duration, efficiency, daytime tiredness, restless sleep, night wake-ups, and time awake, derived from Fitbit and self-report data at daily or weekly resolution. Physical activity includes steps, active and sedentary time, walking duration, and traveled distance from Fitbit and smartphone data at daily or within-day resolution. Social connection includes perceived connection, phone-call time, and desire to connect from self-report and smartphone data at weekly or daily resolution. Screen time includes phone screen time and unlocks from smartphone data at daily or within-day resolution. Academics includes study time on campus, course load, class attendance, and winter and spring GPAs from academic records and smartphone data at term or daily resolution. Mental health includes perceived stress, anxiety, depression, loneliness, and mood from self-report data collected weekly or pre/post. The table also lists college-experience measures, including stressors, coping strategies, unfair treatment, substance use, and open-ended responses, collected repeatedly through self-report. Reference-group attributes include major, socioeconomic and first-generation status, disability status, sleep duration, daily steps, perceived social connection, phone screen time, GPA, perceived stress, and other demographic attributes drawn from self-report, smartphone, and Fitbit data at the student level.}
\renewcommand{\arraystretch}{0.985}
\setlength{\tabcolsep}{3pt}
\setlength{\extrarowheight}{1pt}

\begin{tabular}{
L{0.17\textwidth}
L{0.44\textwidth}
L{0.19\textwidth}
L{\dimexpr0.16\textwidth-6pt\relax}
}
\toprule
\textbf{Data Category} &
\textbf{Measures} &
\textbf{Source} &
\textbf{Resolution} \\
\midrule

\rowcolor{tblbandA}\textbf{Sleep} &
Sleep duration, sleep efficiency, daytime tiredness, restless sleep,
night wake-ups, time awake &
Fitbit; self-report &
Daily; weekly \\

\tblrowline
\rowcolor{tblbandA}\textbf{Physical activity} &
Daily steps, active time, sedentary duration, indoor/outdoor walking duration, total traveled distance &
Fitbit; smartphone &
Daily; within-day \\

\tblrowline
\rowcolor{tblbandA}\textbf{Social connection} &
Perceived social connection, time on phone calls, desire to connect &
Self-report; smartphone &
Weekly; daily \\

\tblrowline
\rowcolor{tblbandA}\textbf{Screen time} &
Phone screen time, phone unlocks &
Smartphone &
Daily; within-day \\

\tblrowline
\rowcolor{tblbandA}\textbf{Academics} &
Study time on campus, course load, class attendance, winter/spring GPAs &
Academic records; smartphone &
Term; daily \\

\tblrowline
\rowcolor{tblbandA}\textbf{Mental health} &
Perceived stress, anxiety, depression, loneliness, mood &
Self-report &
Weekly; pre/post \\

\tblgroupgap

\rowcolor{tblbandD}\textbf{College experiences} &
Stressors, coping strategies, unfair treatment, substance use,
open-ended responses &
Self-report &
Weekly / repeated \\

\tblrowline
\rowcolor{tblbandD}\makecell[tl]{\textbf{Reference-group}\\\textbf{attributes}} &
Major, socioeconomic status, first-generation status, disability status, sleep duration, daily steps, perceived social connection, phone screen time, GPA, perceived stress, and other demographic attributes & Self-report; smartphone; Fitbit & 
Student level \\

\bottomrule
\end{tabular}
\end{table*}

\subsubsection{Dataset} \system{} uses data from a six-year study of undergraduate student life~\cite{zhang2026uwexp,xu2022globem}. The dataset contains 1,234 \revision{student-terms (one record per student per spring term) from 745} students, collected \revision{over} six spring terms (2018 to 2023), each \revision{spanning} ten weeks. The dataset combines repeated self-reports, passively collected smartphone and Fitbit data, and academic records. Self-reports capture wellbeing and college experiences such as stress, mood, social connection, stressors, coping, and unfair treatment. Smartphones and Fitbits capture behaviors such as sleep, physical activity, phone use, and mobility, while academic records provide outcomes and course load. \revision{Inferred categories (e.g., study time, class attendance) are operationalized as in prior work~\cite{wang2015smartgpa,doryab2018extraction,zhang2025towards}. We did not independently assess their accuracy or interpretability.} Table~\ref{tab:data_variables} lists the variables used in \system{}, their sources, and temporal resolution.

\subsubsection{Variable Selection}\label{subsubsec:var_selection} The full dataset contains substantially more variables than \system{} exposes. We screened \revision{136} candidate variables for \textbf{data sufficiency}, \textbf{interpretability}, and \textbf{relevance to student life}, \revision{and retained 76 (Appendix~\ref{app:variables})}. Variables needed adequate coverage and variation and could not be ambiguous or redundant. We required at least 70\% participant coverage and availability across at least two cohort years for self-report and demographic variables. Behavioral variables required at least one daily or within-day summary with at least 50\% coverage. \revision{Four} variables requested by formative participants were \revision{kept even when they fell below these coverage thresholds}. Interpretability was particularly important for passively sensed measures. For example, normalized location entropy \revision{is harder to interpret than} sleep duration, screen time, or daily steps, \revision{so} we prioritized measures students could readily connect to everyday experience. \revision{Table~\ref{tab:variable_list} (Appendix~\ref{app:variables}) summarizes all measures shown in \system{} and their data coverage at screening.} At the same time, the formative interviews surfaced important aspects of college life beyond sensing, including mental health, academics, stressors and coping, which were also available in the dataset through students' self-reports and academic records.

\subsubsection{View-Specific Preparation} Selected variables are then prepared at the resolution needed by each view. Where-I-stand views preserve distributions across students and time, the role-model view aggregates relevant measures within parts of the day, and the solidarity view aligns repeated behavioral and self-report measures across the term. \revision{Each student's term value averages the days with data, and missing values are not imputed (Appendix~\ref{app:variables}).}

\subsubsection{Privacy-Constrained Queries} Given the sensitivity of the dataset, \revision{individual values appear only as unlabeled points within distributions. No rows or identifiers are exposed}. The data are anonymized before entering the system. \revision{A validator requires} at least five student\revision{-terms for every combination of reference group, measure, and time cell}. If a combination falls below this threshold, the system withholds downstream information for that group.


\subsection{User Interface}\label{subsec:system_ui}

\system{} \revision{organizes exploration in four steps.} Students (1) first orient themselves to the dataset and select their topics of interest, (2) record their expectations before seeing any peer data, (3) construct a reference group, and (4) choose how to examine that group. The reference group is shared across all three comparison views and can be revised whenever the student's question changes.

\begin{figure*}[t] 
    \centering
    \includegraphics[width=\textwidth]{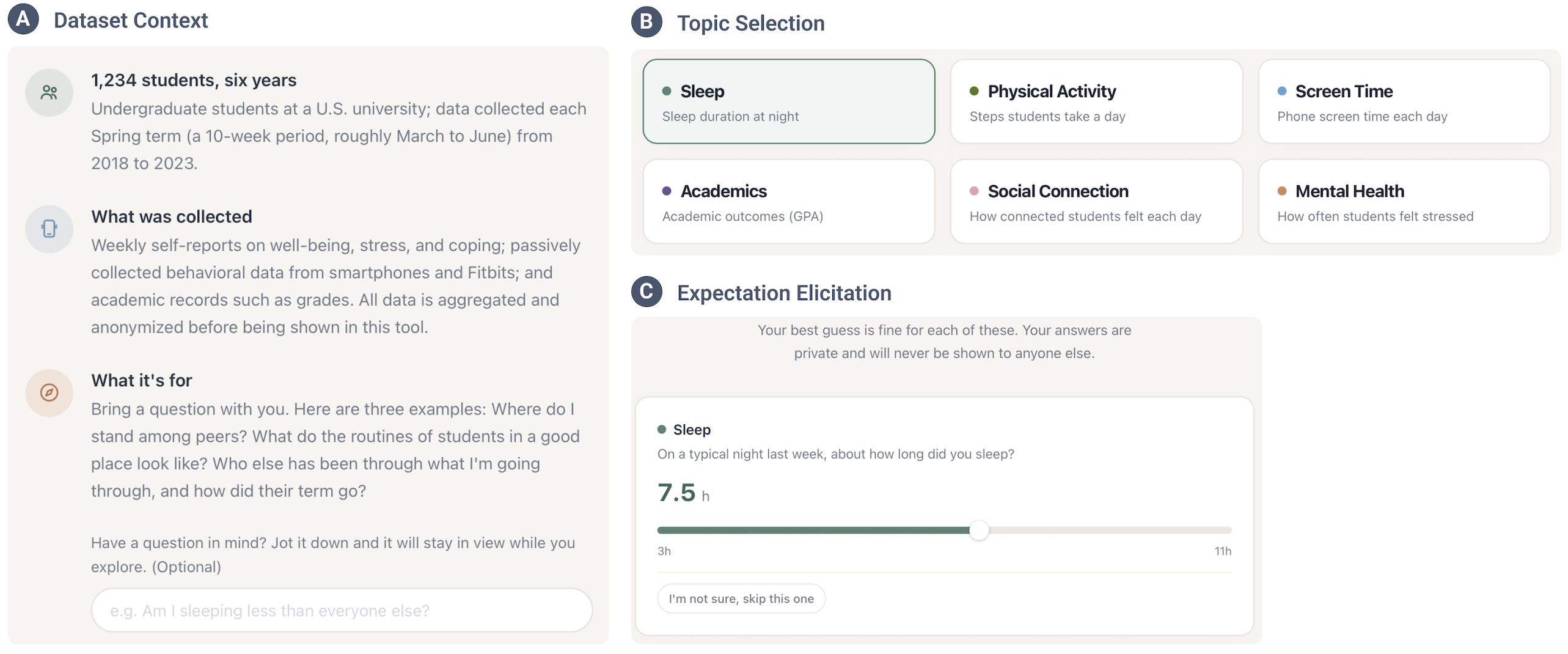}
    \caption{\textbf{\system{} onboarding and expectation elicitation.} (A) Students first receive context about the longitudinal dataset and may enter a question they want to explore. (B) They select aspects of college life that interest them. (C) Before seeing peer data, students record their own estimates for the selected topics or skip estimates they are unsure about.}
    \label{fig:onboarding}
    \Description{Three-part screenshot of the SEEN onboarding flow. Panel A, Dataset Context, explains that the dataset contains six years of data from 1,234 undergraduate students, describes the collected self-report, smartphone, Fitbit, and academic-record data, and gives example questions students might explore. It also includes an optional text box for entering a personal question. Panel B, Topic Selection, presents six selectable topics: sleep, physical activity, screen time, academics, social connection, and mental health. Panel C, Expectation Elicitation, asks students to estimate their own behavior for selected topics before viewing peer data. The example shown asks for typical nightly sleep duration using a slider, with a current estimate of 7.5 hours and an option to skip if unsure.}
\end{figure*}

\vspace{1mm}
\noindent\textbf{Onboarding, Topic Selection, and Expectation Elicitation.} \system{} begins by explaining what the dataset contains and what students can use it for. It presents example questions such as \emph{Where do I stand among peers?}, \emph{What do the routines of students in a good place look like?}, and \emph{Who else has been through what I'm going through?} Students can also enter their own question to keep in view during exploration (Figure~\ref{fig:onboarding}a). Students next choose one or more of six topics: \emph{Sleep}, \emph{Physical Activity}, \emph{Screen Time}, \emph{Academics}, \emph{Social Connection}, and \emph{Mental Health} (Figure~\ref{fig:onboarding}b; \revision{\elemref{el:entry}}). These selections determine \revision{what they encounter first, not what they can explore later}. Before revealing peer data, \system{} asks students \revision{to estimate} their own values for the selected topics (Figure~\ref{fig:onboarding}c; \revision{\elemref{el:elicitation}}). Students can skip estimates they are unsure about. These \revision{estimates} are later shown in comparison views where self--peer comparison is appropriate.

\begin{figure*}[b] 
    \centering
    \includegraphics[width=\textwidth]{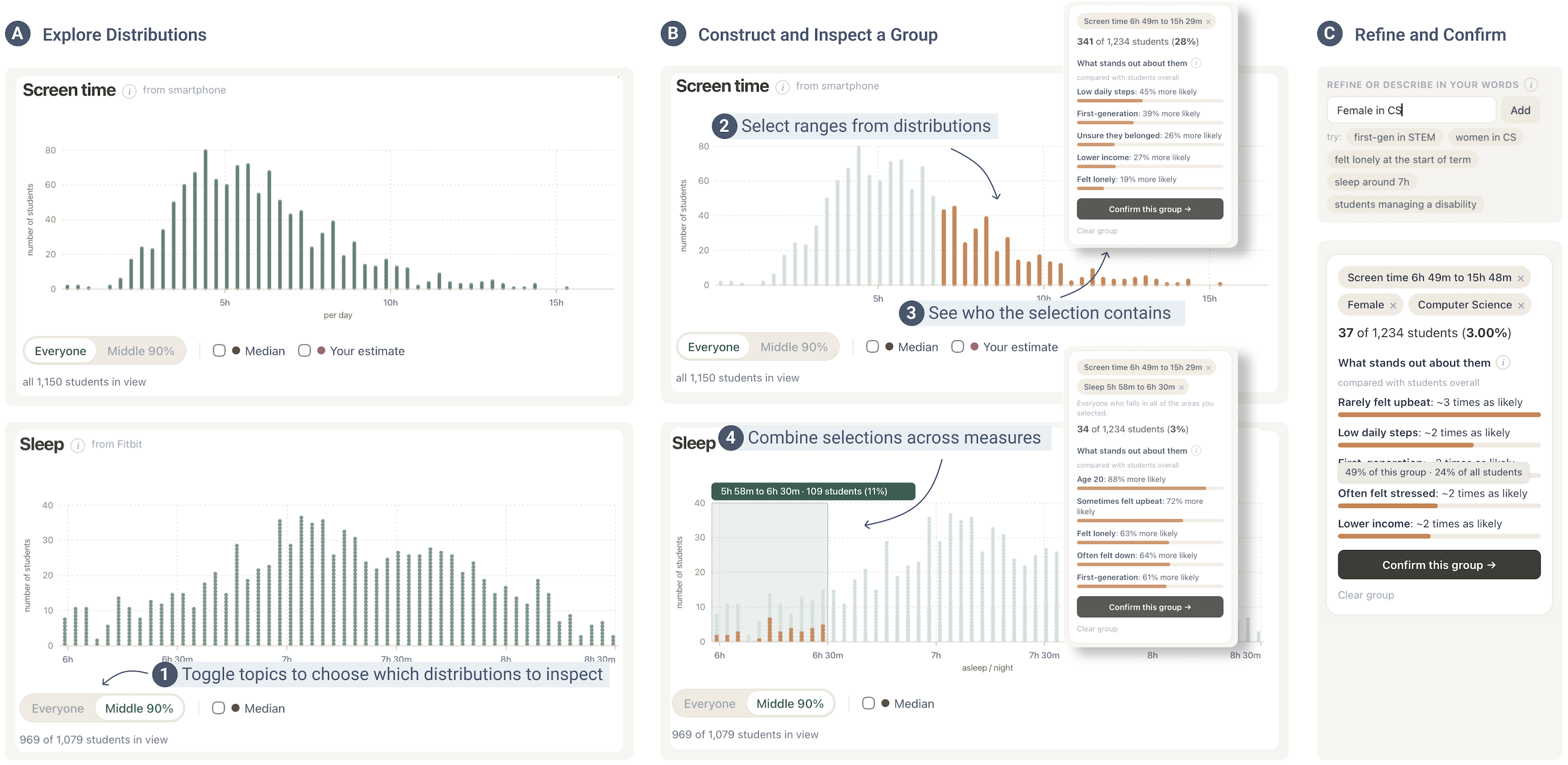}
    \caption{\textbf{Constructing a reference group in \system{}.}
    (A) Students inspect population distributions and can toggle between the full distribution and the middle 90\%.
    (B) They select ranges, inspect the resulting group's size and distinguishing characteristics, and combine selections across measures.
    (C) Students can further refine the group using natural language before confirming it.}
    \label{fig:reference_group}
    \Description{Three-part screenshot showing how students construct a reference group in SEEN. Panel A, Explore Distributions, shows population distributions for measures such as screen time and sleep, with controls to view either the full population or the middle 90 percent and markers for the median and the student's estimate. Panel B, Construct and Inspect a Group, shows students selecting ranges directly from these distributions, combining selections across measures, and inspecting the resulting group's size and characteristics that differ from the overall student population. Panel C, Refine and Confirm, shows a natural-language input for adding attributes such as gender or major and a summary of the resulting group before confirmation. Together, the panels illustrate how students move from inspecting population distributions to constructing, inspecting, refining, and confirming a reference group for comparison.}
\end{figure*}
\begin{figure*}[t] 
    \centering
    \includegraphics[width=0.98\textwidth]{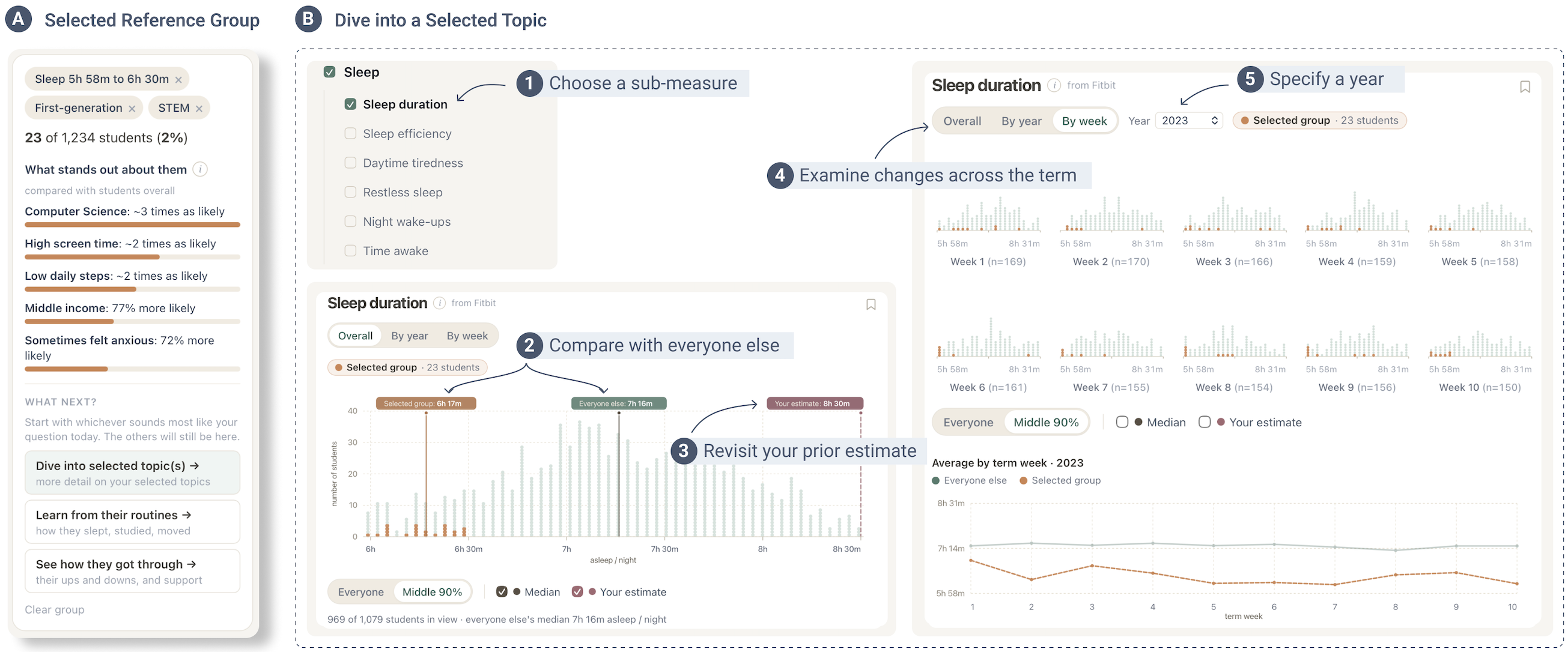}
    \caption{\textbf{The where-I-stand view (diving into selected topic(s)).}
    (A) The confirmed reference group carries into the comparison view.
    (B) Students choose a finer-grained measure within a topic, compare the selected group with everyone else and their prior estimate, examine how the comparison changes across the term, and optionally specify a cohort year. \revision{The \emph{n} beside each week counts all students with data in that week. The size of the selected group (23 students here) appears beside the chart title.}}
    \label{fig:dive_in}
    \Description{Two-part screenshot of the where-I-stand view in SEEN. Panel A shows the confirmed reference group, defined here by sleep duration, first-generation status, and STEM status, along with the group size and characteristics that differ from the overall student population. Panel B shows exploration of the selected topic, sleep. Students first choose a sub-measure such as sleep duration, then compare the selected group with everyone else and with their own prior estimate using a distribution plot. They can also inspect how the comparison changes across the ten weeks of a term through weekly distributions and an average-by-week line chart, and can optionally select a cohort year. Numbered annotations indicate the main interactions: choosing a sub-measure, comparing with everyone else, revisiting the prior estimate, examining changes across the term, and specifying a year.}
\end{figure*}
\begin{figure*}[b] 
    \centering
    \includegraphics[width=0.984\textwidth]{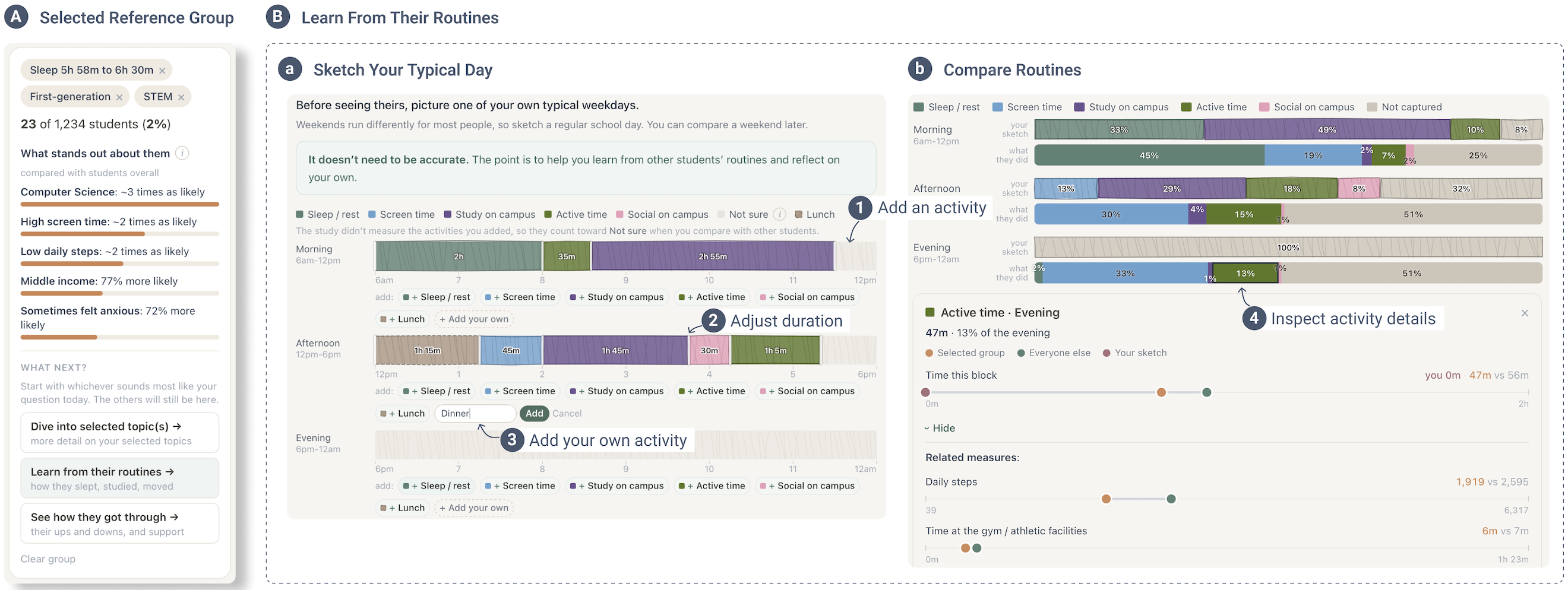}
    \caption{\textbf{The role-model view (learning from peer routines).}
    (A) The selected reference group carries into the view. (B-a) Before seeing peers' routines, students sketch one of their own typical weekdays by adding activities, adjusting their duration, or adding activities in their own words. (B-b) \system{} then compares this sketch with group-level routines inferred from smartphone and Fitbit data. Students can inspect individual activity blocks and related behavioral measures for additional context.}
    \label{fig:routines}
    \Description{Two-part screenshot of the role-model view in SEEN. Panel A shows the selected reference group, defined by sleep duration, first-generation status, and STEM status, together with the group size and characteristics that differ from the overall student population. Panel B contains two stages. In B-a, students sketch a typical weekday across morning, afternoon, and evening by adding activities such as sleep, screen time, studying, physical activity, and social activity, adjusting their durations, or adding custom activities. In B-b, SEEN compares the student's sketch with group-level peer routines using stacked activity timelines for the same parts of the day. Students can select an activity block to inspect its duration and related behavioral measures, such as daily steps or time at athletic facilities. Numbered annotations highlight adding activities, adjusting duration, adding a custom activity, and inspecting activity details.}
\end{figure*}
\begin{figure*}[t] 
    \centering
    \includegraphics[width=0.928\textwidth]{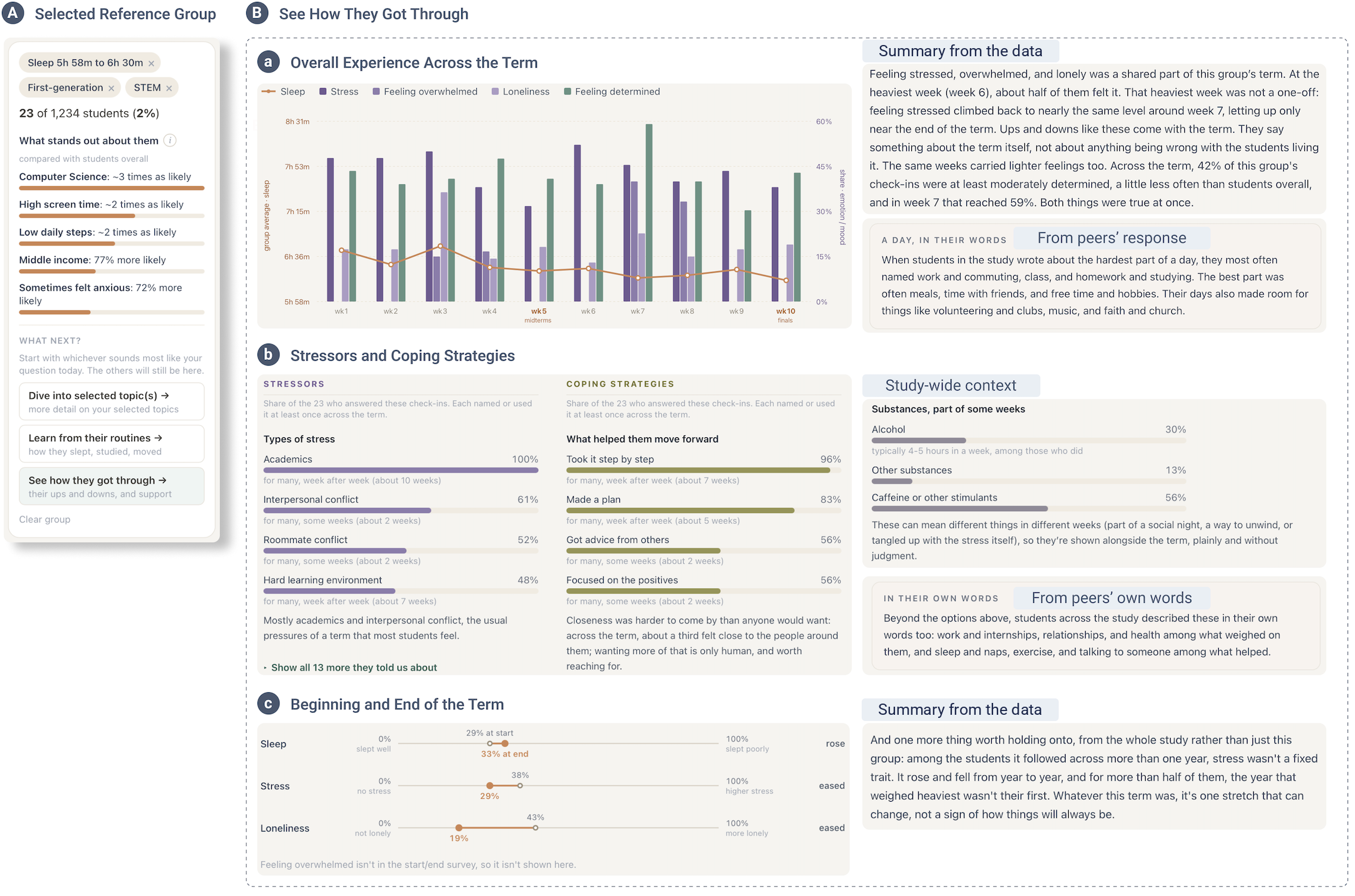}
    \caption{\textbf{The solidarity view (see how they got through).}
    (A) The selected reference group carries into the view. (B) \system{} presents the group's experience through three perspectives: (a) how selected measures changed across the term, (b) stressors and coping strategies reported during the term, and (c) differences between the beginning and end of the term. Alongside these visualizations, the system provides contextual information, including \revision{template-based summaries filled from the group's statistics,} study-wide context, and information drawn from peers' responses and own words. \revision{Panel (a) uses two vertical scales: the line (a sensed behavior, here sleep) is read against the left axis and the bars (share of weekly check-ins reporting each feeling) against the right axis. The shaded labels on the right (e.g., ``Summary from the data'') are annotations added for this figure and do not appear in the interface.}}
    \label{fig:got-through}
    \Description{Two-part screenshot of the solidarity view in SEEN. Panel A shows the selected reference group, defined by sleep duration, first-generation status, and STEM status, together with the group size and characteristics that differ from the overall student population. Panel B presents the group's experiences across three sections. Section B-a, Overall Experience Across the Term, combines weekly measures such as sleep, stress, feeling overwhelmed, loneliness, and determination across ten weeks, with accompanying system-provided context and excerpts summarized from peers' responses. Section B-b, Stressors and Coping Strategies, lists common stressors and coping responses with their prevalence across the group, alongside study-wide context and peers' own words. Section B-c, Beginning and End of the Term, compares measures such as sleep, stress, and loneliness at the start and end of the term, with system-provided interpretation of how these experiences changed. Together, the view combines longitudinal trends, reported stressors and coping, and contextual text to help students recognize shared experiences over time.}
\end{figure*}
\vspace{1mm}
\noindent\textbf{Constructing a Reference Group.}
The overview presents distributions for the \revision{selected topics}. Each shows the range across students, not an average or rank (Figure~\ref{fig:reference_group}a). Students construct a reference group from these distributions by selecting a value or brushing a range. Selections \revision{can} cross-filter \revision{across measures}.

As the reference group changes, a sidebar reports the number and proportion of students selected, \revision{under the heading \emph{What stands out about them,}} and highlights characteristics that are more common in the selected group than in the broader student population. This feedback allows students to inspect whom their selections have produced before they use the group for comparison. Students can also inspect distributions across the six cohort years, display the median, and switch between the full distribution and the middle 90\% when extreme values compress the visible range~\revision{(\elemref{el:band})}.

Students can further refine the reference group using free text, for example, ``first-gen students in STEM.'' \revision{A rule-based matcher maps each description to} predefined dataset attributes, \revision{shows each match as a removable chip with the resulting group's size, and names any phrases that it cannot match. No language model runs while a student uses \system{}. Typed language is used only to describe a group, and visualization remains the main interface.} Once \revision{the student confirms a group}, \system{} presents three ways of examining the same peers~\revision{(\elemref{el:whowhy})}. We \revision{call these} the \emph{where-I-stand}, \emph{role-model}, and \emph{solidarity} views. \revision{The interface labels them} \emph{Dive into selected topic(s)}, \emph{Learn from their routines}, and \emph{See how they got through}.

\vspace{1mm}
\noindent\textbf{Where-I-Stand View (Dive into selected topic(s)).} The where-I-stand view supports more detailed examination of the selected reference group (Figure~\ref{fig:dive_in}; \revision{\elemref{el:stand}}). Students first choose a finer-grained measure within a topic. For example, \emph{Sleep} includes sleep duration, sleep efficiency, daytime tiredness, restless sleep, night wake-ups, and time awake. They can then compare the selected group with everyone else~\revision{(\elemref{el:submeasures})} and, where available, revisit \revision{their} onboarding \revision{estimate}. Students can also examine these comparisons overall, by cohort year, or across \revision{the ten} weeks of the academic term. 

\vspace{1mm}
\noindent\textbf{Role-Model View (Learn from their routines).} The role-model view summarizes how the reference group spends different parts of a typical day, showing a partitioned timeline as stacked bars. Before seeing the group's routine, students sketch their own typical weekday by adding activities such as sleep/rest, screen time, study on campus, physical activity, and social activity, adjusting their duration, or adding activities in their own words (Figure~\ref{fig:routines}; \revision{\elemref{el:rolemodel}}). 

The system places this sketch alongside group-level routines inferred from smartphone and fitness tracker data for four parts of the day: morning (6am - 12pm), afternoon (12pm - 6pm), evening (6pm - 12am), and night (12am - 6am). Students can inspect individual activity blocks and related behavioral measures, compare weekdays and weekends, and filter by cohort year or week of the term. Because these routines are inferred from passive sensing rather than direct observation, \system{} describes them as approximations \revision{(from session 11)}. Sensors may miss or misclassify activities and cannot provide a complete account of how students spent their time. The view \revision{is meant to present} patterns in what the group tended to do, \revision{not to imply that} particular behaviors caused their outcomes.

\vspace{1mm}
\noindent\textbf{Solidarity View (See how they got through).} The solidarity view focuses on how the reference group's experiences unfolded across the term. Rather than positioning the student against peers, the view brings together three forms of evidence about what peers experienced and how those experiences changed over \revision{the term~(\elemref{el:solidarity})}.

First, a week-by-week visualization \revision{shows how self-reported experiences such as stress and loneliness change across the term alongside a behavioral measure} (Figure~\ref{fig:got-through}a). Midterms and finals are marked on the timeline for academic context. \revision{A dual-axis chart lets students read both  \revision{against the same weeks}. Each axis takes its series' color, and scales stay the same across views.}
Second, the system presents common stressors and coping strategies reported by the group (Figure~\ref{fig:got-through}b). Third, it compares wellbeing measures collected near the start and end of the term (Figure~\ref{fig:got-through}c).

Alongside these visualizations, \system{} provides study-wide context, brief \revision{template-based} summaries, and information drawn from peers' responses and own words (Figure~\ref{fig:got-through}, right panel). To limit unsupported interpretation, summaries \revision{are fixed templates, drafted in advance with an LLM and proofread by a researcher, and then filled in with the selected group's statistics. They are} visually distinguished from \revision{the content that peers themselves provided}.

\vspace{1mm}
\noindent\revision{\textbf{Providing Contextual Information to Guide Interpretation.} To help students interpret a comparison, \system{} shows who is in the reference group~(\elemref{el:cues}). A persistent sidebar lists up to five traits over-represented in the group, spanning demographics, mental wellbeing, and behavior (e.g., Figure~\ref{fig:got-through}A). The role-model and solidarity views show several measures together for more context. The where-I-stand view shows one measure per chart, since one distribution answers where a student stands. \system{} presents descriptive summaries and was not designed to support causal inference. On-screen text such as ``\emph{These are patterns among students, not causes}'' tries to guide interpretation, but some wording may invite causal readings, such as the panel title ``\emph{What helped them move forward}.''}

\vspace{1mm}
\noindent\textbf{Supporting Discoverability and Reflection.} \system{} \revision{also helps} students learn the interface and carry insights across exploration. \textbf{Guided tours} introduce less obvious interactions when students first encounter a new view~\revision{(\elemref{el:tours})}. \revision{The} tours include live demonstrations \revision{such as brushing} a distribution to select a reference group or interacting with elements within a comparison view. \revision{Appendix~\ref{app:onboarding} lists the tours and their steps, with example screenshots.}

Students can \textbf{save figures} that they find interesting or meaningful during exploration~\revision{(\elemref{el:save})}. Saved figures are collected for a final reflection, where students can revisit and reflect on what stood out or changed their understanding. Explanations of measures and how they were collected remain available on demand in the interface.

\subsection{Implementation}

\system{} is implemented as a web application using React, Next.js, and TypeScript, with visualizations built as custom SVG components. An offline Python/pandas pipeline processes the longitudinal dataset into de-identified, pre-aggregated data used by the application. The system \revision{applies the five-student-term minimum before returning values}. We used Claude Code to generate and revise frontend, backend, and visualization code, while researchers specified system behavior and verified interactions and data-processing logic. The student records were \revision{never} provided to Claude Code.

\subsection{Validation of the Free-Text Matcher}\label{subsec:llm_validation}
 
\revision{A typed description could select an unintended group without the student noticing. During the evaluation study~(Section~\ref{subsec:eval_study}), the \mbox{moderator} pointed out the unsupported or unintended matches they noticed, and the participant revised the group. Mismatches that went unnoticed may remain. To estimate how often a mismatch would go unnoticed without a moderator, we tested the free-text matcher on 121 descriptions in two rounds.  In 98 (81\%), no wrong group was shown without notice. Of these, 71 matched as expected and 27 failed safely by naming the unmatched phrase. The remaining 23 descriptions~(19\%) produced silent mismatches. Appendix~\ref{app:llm_validation} reports the results by round and by kind of description.}
\section{Evaluation Study}\label{subsec:eval_study}

We conducted an exploratory mixed-methods study with 18 undergraduate students across two institutions to examine how students engage in open-ended peer comparison. Participants received no assigned comparison task or reference group; instead, they chose what they wanted to understand, which peers they considered relevant, and which parts of the system to explore. We combined think-aloud exploration, surveys, interaction logs, and a post-session interview to examine how comparison questions and reference groups developed, how participants interpreted the evidence provided by the three comparison views, and what they took away from the experience. Use of the existing dataset and its presentation through \system{} were approved under our institutional data-use and IRB protocols.

\begin{table*}[t]
\centering
\small
\caption{\textbf{Main-study participant demographics and screening characteristics.}
Goals: O~=~overall picture; E~=~where I stand; I~=~learn from successful students; R~=~shared struggles.
PNR~=~prefer not to respond; $\dagger$~=~also participated in the formative study.
PHQ-4 screening: 9 \revision{of the 18 participants were in the }none/minimal \revision{range} and 9 \revision{were in the} mild \revision{range}.}
\label{tab:demographics}

\renewcommand{\arraystretch}{1.326}
\setlength{\tabcolsep}{5pt}

\begin{tabular}{
@{}
L{0.07\textwidth}
L{0.08\textwidth}
L{0.09\textwidth}
L{0.10\textwidth}
L{0.14\textwidth}
p{\dimexpr0.41\textwidth-12\tabcolsep\relax}
L{0.11\textwidth}
@{}
}
\toprule
\textbf{PID} &
\textbf{Year} &
\textbf{Gender} &
\textbf{First-gen} &
\textbf{Major} &
\textbf{College Experience} &
\textbf{Goals} \\
\midrule
\rowcolor{rowgray}U2-1  & Third  & Man   & No  & Computing     & Managing well          & E \\
U2-2  & Fourth & Man   & No  & Computing     & Managing well          & O, I \\
\rowcolor{rowgray}U1-3  & Third  & Man   & No  & Computing     & Managing well          & I, R \\
U2-4  & Second & Man   & Yes & Computing     & Okay, some challenges  & O, E \\
\rowcolor{rowgray}U1-5  & Fourth & Woman & No  & Non-computing & Okay, some challenges  & O, E, I \\
U1-6  & Second & Man   & No  & Non-computing & Managing well          & Not sure \\
\rowcolor{rowgray}U1-7  & Second & Woman & No  & Non-computing & Okay, some challenges  & E \\
U2-8  & Third  & Woman & No  & Computing     & Okay, some challenges  & E, I, R \\
\rowcolor{rowgray}U2-9  & Fourth & Woman & No  & Computing     & Managing well          & O, I, R \\
U2-10 & Second & Man   & No  & Computing     & Okay, some challenges  & O, E, I, R \\
\rowcolor{rowgray}U2-11 & Second & Woman & Yes & Computing     & Okay, some challenges  & O, E, I, R \\
U1-12$^\dagger$ & Fourth & PNR & Yes & Computing & Managing well          & I, R \\
\rowcolor{rowgray}U2-13 & Third  & Man   & No  & Computing     & Okay, some challenges  & I, R \\
U2-14 & Second & Man   & No  & Computing     & Managing well          & O, E, I \\
\rowcolor{rowgray}U1-15$^\dagger$ & Third & Man & No & Computing & Struggling quite a bit & O, E, I \\
U2-16 & Second & Man   & No  & Computing     & Managing well          & O, E, I, R \\
\rowcolor{rowgray}U2-17 & Fourth & Man   & No  & Computing     & Managing well          & O, E, I, R \\
U2-18 & Fourth & Woman & Yes & Computing     & Okay, some challenges  & O, I \\
\bottomrule
\end{tabular}

\Description{Table of 18 main-study participants showing year, gender, first-generation status, major category, self-described college experience, and initial comparison goals. Participants were second- through fourth-year students. The sample included 11 men, 6 women, and 1 participant who preferred not to report gender; 4 were first-generation students. Fifteen had computing-related majors and three had non-computing majors. Nine described themselves as managing well, eight as doing okay with some challenges, and one as struggling quite a bit.}
\end{table*}
\subsection{Participants}
We recruited undergraduate students through student Slack channels, direct outreach, and university advisors. Because the system presents wellbeing data and invites personal reflection, prospective participants completed the PHQ-4~\cite{kroenke2009ultra}. Per our IRB-approved protocol, students scoring 6 or above were not enrolled and instead received campus mental-health resources. In total, we recruited 18 participants (Table~\ref{tab:demographics}), six were from U1 and twelve from U2. We recruited more participants from U2 because formative participants frequently viewed same-institution students as particularly relevant peers. Two evaluation participants had also participated in the formative study. Each participant received a $\$30$ gift card.

\subsection{Study Design}\label{subsec:study_design}

Before data collection, we piloted the full protocol with one participant, who was excluded from analysis; the pilot helped us resolve interface breakdowns and adjust time across study activities. During the study, we used the \gls{rite} method~\cite{medlock2002using} to address usability problems as they arose. The three comparison views and data-aggregation pipeline remained unchanged. Revisions were navigation fixes, usability improvements, and \revision{clearer on-screen text, plus one small feature (reopening the sketch). Thus, interaction counts and pooled survey responses span several system builds}. \revision{Appendix~\ref{app:rite} documents these changes.}

\vspace{1mm}
\noindent\textbf{Pre- and Post-session Measures.} We administered two repeated measures corresponding to anticipated outcomes of the role-model and solidarity comparisons. State self-efficacy was measured using three items adapted from the General Self-Efficacy Scale~\cite{schwarzer1995generalized} and reworded for the college context (rated 1 to 4), and sense of belonging using three items adapted from prior university-setting research~\cite{walton2007question} (rated 1 to 7, with one reverse-scored)~\cite{walton2007question,schunk1985peer,schunk1987peermodel}. We did not use a repeated measure for the where-I-stand view. Directly measuring calibration would require eliciting a prior estimate for the particular variable later explored, which would conflict with our open-ended design. We therefore assessed perceived recalibration retrospectively after the session by asking participants to reflect on the accuracy of their prior understanding of where they stood. \revision{Appendix~\ref{app:surveys} lists all survey items and their response scales.}

\vspace{1mm}
\noindent\textbf{Post-only Measures.}
The post-session survey assessed whether exploration prompted participants to reconsider their situation~\cite{grant2002self}, along with cognitive clarity, behavioral intention~\cite{ajzen1991theory}, and emotional valence. For the \emph{where-I-stand} view, participants \revision{answered one item, ``\emph{Before today, how accurate was your sense of where you stood compared to other students?}'' (Appendix~\ref{app:surveys})}; we interpret this as perceived recalibration rather than objective calibration \mbox{accuracy}~\cite{festinger1954theory,kimExplainingGapVisualizing2017}. \mbox{Participants} also selected the comparison views that they found most useful, which we treat as indicators of preference.

\vspace{1mm}
\noindent\textbf{Interaction Logs and Follow-up Interview.} Interaction logs captured session timing, entries into comparison views, visualization interactions, tour events, \revision{and the text of saved notes}. The follow-up interview asked what participants had hoped to learn, what stood out or confused them, what they took away, and whether their confidence, belonging, stress, or intentions had changed. We also probed moments of discomfort, distrust, confusion, or feeling unrepresented by the data. During think-aloud exploration, the moderator encouraged participants to verbalize their reasoning and answered questions about the interface, measure definitions, and data provenance. \revision{The moderator} also pointed out available interactions or views \revision{in every session, and in nine of the 18 sessions pointed to an unopened view}. We therefore treat participants' interpretations as qualitative evidence \revision{and we do not assume} that all navigation or measure understanding \revision{was unassisted}.

\subsection{Procedure}\label{subsec:procedure}
Sessions were conducted individually over Zoom and were scheduled for 75--90 minutes, with some sessions lasting up to 100 minutes. All sessions were screen- and audio-recorded with \revision{participants'} consent. Each session included the following five stages.

\vspace{1mm}
\noindent\textbf{Introduction.} Sessions began \revision{by introducing} the study as an evaluation of a tool that lets college students explore data about how past peers lived, felt, and did in school. We explained that we wanted to learn how students make sense of such data, \revision{noting} that there were no right or wrong answers and that their reactions would inform future design. \revision{Appendix~\ref{app:session_script} gives the script and interview guide.}

\vspace{1mm}
\noindent\textbf{Pre-session survey.} Participants completed it independently in about three minutes, with screen sharing paused and researcher audio and video off, to reduce the sense of being observed.

\vspace{1mm}
\noindent\textbf{Open-ended Exploration.} Participants were told that the system contained aggregated and anonymized data collected with consent from more than 1,200 students across six years and that none of the records were their own. They received no assigned tasks, predetermined reference groups, or researcher-led tutorial, instead relying on the onboarding~\revision{(Figure~\ref{fig:onboarding})} and guided tours \revision{(Appendix~\ref{app:onboarding})} while thinking aloud, \revision{and could ask the moderator questions}.

\vspace{1mm}
\noindent\textbf{Post-survey.} After exploring, participants completed the post-session survey independently in approximately five minutes.

\vspace{1mm}
\noindent\textbf{Semi-structured Interview \& Debrief.} Sessions concluded with the semi-structured follow-up interview \revision{and a debrief}. 

\subsection{Data Analysis}

For survey data, we computed multi-item scales as item means and report all measures descriptively given the small sample \revision{size} and lack of a control condition. For qualitative analysis, we transcribed and anonymized the think-aloud and interview recordings. \revision{An LLM} was used only to propose candidate codes based on researchers' observational notes, memos, and interview protocol\footnote{Claude Opus 5.}~\cite{xiao2023supporting,chew2023llm,gao2024collabcoder}. The LLM did not code transcripts or determine the final themes. One researcher verified the candidate codes against the transcripts and recordings, manually coded five transcripts while refining the codebook and grouping codes into themes, and then coded the remaining transcripts and re-coded the initial five using the final scheme. The other researchers reviewed a selection of transcripts and recordings, and the team discussed and reached consensus on the \revision{final themes, which we report in the following section}.

\section{Findings}

Participants spent a median of 54.1 minutes exploring \system{} (IQR = 44.5--64.0), exceeding the planned 40 minutes. They valued access to aspects of peer life that were normally hard to observe. During exploration, their questions sometimes developed in response to the data, and which peers seemed relevant depended on what they wanted to learn. Their immediate takeaways ranged from reassurance and revised views of where they stood to possible routine changes. We organize the findings by research question.

\subsection{What Peer Data Made Visible, and What Remained Missing (RQ1)}\label{subsec:findings_data}

\vspace{1mm}
\noindent\textbf{The dataset provided access to information peers rarely disclosed or that students observed only within their immediate circle.} Some information participants wanted to see, including GPA and mental health, was hard to learn through everyday interactions. U1-5 noted that at their university, ``\emph{a lot of people\dots don't really talk about their grades, and they don't talk about their life.}'' U2-13 similarly described mental health as ``\emph{always something that's not talked about that much.}'' Participants were also drawn to peers' struggles and coping strategies. U2-13 explained that although they knew ``\emph{in my head}'' that other students struggled, ``\emph{everyone only highlights their successes.}'' U2-9 especially valued peers' own accounts of these experiences because they felt ``\emph{more, like, personal and, like, relatable}'' than aggregate measures alone. Other behaviors, such as sleep, screen time, and daily routines, were more visible but mainly through participants' immediate friends. U2-14 and U2-17 noted that these circles gave only a limited view of how students generally lived. Seeing a broader population \revision{of students} gave participants another reference point and sometimes led them to reconsider what they had viewed as a ``\emph{normal}'' \revision{college} student experience.

\vspace{1mm}
\noindent\textbf{The missing information participants found had two different causes.} First, participants wanted information that the current system did not provide. U2-14, for example, wanted course credits rather than only course counts, arguing that credits would better distinguish workloads that could appear similar based on the number of courses alone. Participants also wanted richer accounts of everyday activities. U2-17 wanted to distinguish attending class from studying in libraries, doing homework or working with a study group, attending office hours, and participating in clubs or other student organizations. Participants also asked for more detailed daily routines, such as office hours, study groups, and extracurricular activities (U1-7, U2-10, U2-17). For coping, U2-10 found descriptions such as ``\emph{took it step by step}'' too ``\emph{hand-wavy}'' and wanted more concrete accounts of what their peers had actually done.

Second, some information was available but hard to interpret because of how behaviors were inferred or presented. \emph{Study on campus} was a prominent example. U2-17 initially interpreted it as studying more broadly, but after learning that \revision{it} did not capture studying in libraries or elsewhere, they called the category ``\emph{pretty broad}'' and ``\emph{not as helpful}'' for understanding how students spent their time. \emph{Screen time} raised a different ambiguity. U2-13 could see an hour of phone activity \revision{in} a six-hour nighttime period but could not tell whether it was continuous use or several brief checks. \revision{Total screen time also} did not reveal whether the phone was used for studying, work, or leisure (e.g., U2-2, U1-15, U2-16). \revision{Coverage shapes trust. Class attendance, the lowest-coverage measure (Table~\ref{tab:variable_list}, Appendix~\ref{app:variables}), drew repeated questions about accuracy. U1-7 did not think ``\emph{the actual number would be that low,}'' U2-1 called it ``\emph{drastically low,''} and U1-6 asked how it was being tracked.}

\subsection{How Participants Formed Comparison Purposes and Reference Groups (RQ2)}\label{subsec:findings_groups}

\begin{figure*}[t]
    \centering
    \includegraphics[width=\textwidth]{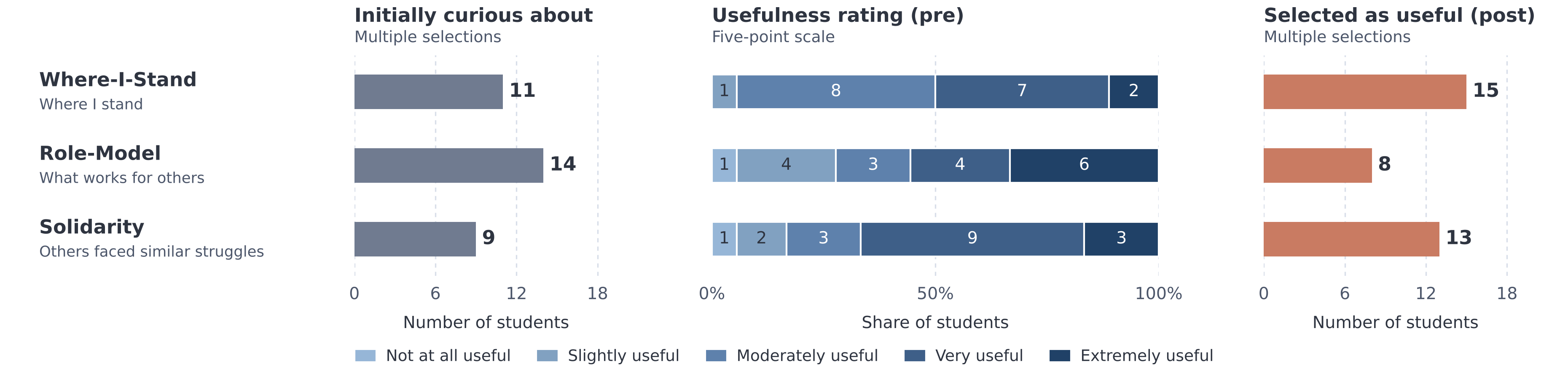}
    \caption{\textbf{Curiosity and perceived usefulness across comparison views.}  Left: the number of students who initially selected each comparison goal as something they were curious about. Center: pre-session usefulness ratings for each view on a five-point scale. Right: the number of students who selected each view as useful after exploration. The curiosity and post-session questions allowed multiple selections, so their counts can sum to more than 18; the pre-session ratings include one rating per participant for every view.}
    \label{fig:usefulness}
    \Description{Three-panel chart comparing curiosity and perceived usefulness for the Where-I-Stand, Role-Model, and Solidarity views among 18 participants. The left panel shows how many participants initially selected each comparison goal as something they were curious about: 11 for Where-I-Stand, 14 for Role-Model, and 9 for Solidarity. The center panel shows pre-session usefulness ratings on a five-point scale. Where-I-Stand received ratings of 1 slightly useful, 8 moderately useful, 7 very useful, and 2 extremely useful. Role-Model received 1 not at all useful, 4 slightly useful, 3 moderately useful, 4 very useful, and 6 extremely useful. Solidarity received 1 not at all useful, 2 slightly useful, 3 moderately useful, 9 very useful, and 3 extremely useful. The right panel shows how many participants selected each view as useful after exploration: 15 for Where-I-Stand, 8 for Role-Model, and 13 for Solidarity.}
\end{figure*}

\vspace{1mm}
\noindent\textbf{The three purposes captured participants' initial interests, but comparison could also determine whether change was needed.} U2-18, \revision{for example}, described the onboarding example questions as ``\emph{definitely the questions that I think about,}'' explaining that in high school they had been able to ``\emph{directly compare myself to\dots other people,}'' a reference point that they felt college had taken away. U1-7 approached the role-model question directly, looking at high-GPA students with relatively modest study time and then asking, ``\emph{what strategy did they use?}'' U2-13 was interested in whether other students \revision{had} also experienced similar struggles \revision{and wanted} to see ``\emph{how true that is}'' and ``\emph{what they did to\dots resolve that.}''

Exploration also surfaced a use of comparison not fully captured by our three initial questions: deciding whether change was needed at all. U2-1 deliberately looked for students with ``\emph{high GPA and low class attendance.}'' U1-5 said that moving among comparisons made them feel ``\emph{like I'm not the worst college student.}'' U1-6 wanted population data to put one unusually high-performing acquaintance in context and concluded that the person might be ``\emph{just an extreme one.}'' These participants were not necessarily searching for a \revision{role} model to follow. Comparison could instead change whether their own behavior seemed a problem that required improvement.

\vspace{1mm}
\noindent\textbf{Reference groups were social reference points and also tools for inquiry.} Some reference-group choices echoed our formative study. Participants combined demographic and situational attributes when these traits seemed relevant to the experience they wanted to understand. U2-13 chose first-generation STEM students because the group ``\emph{described me the best},'' while U1-12 valued seeing ``\emph{people in my actual situation}'' when examining coping.

Participants also constructed groups from behaviors and academic outcomes. Through brushing \revision{(Figure~\ref{fig:reference_group}b)}, they selected peers by attributes such as sleep \revision{duration}, phone use, physical activity, stress, and GPA. U2-10, for example, selected students who ``\emph{sleep between\dots 6.30 and 7.30}'' and were ``\emph{moderately connected,}'' explaining, ``\emph{I'm from this group.}'' U2-18 brushed across multiple behavioral measures until the ranges resembled their own day. U2-2 took another approach, building a group of students with a 4.0 GPA not because they considered them similar, but because they wanted to see their sleep, stress, attendance, and other behaviors.

More unexpectedly, group construction sometimes generated the next comparison rather than merely implementing a pre-specified question. U2-2 examined the 4.0-GPA group and reacted negatively to its profile---``\emph{more stressed, they exercise less\dots and they sleep poorly}''---then widened the threshold to 3.9 and watched how the group changed. U2-10 saved one group and then set out to ``\emph{compare this to people who barely sleep,}'' followed by ``\emph{people that are high-stressed,}'' eventually concluding that there ``\emph{seems like there is no correlation.}'' In these episodes, constructing and revising groups became part of investigating the data itself. Reference-group selection was therefore not only a setup step for comparison; participants also used it to probe patterns and formulate what to examine next.

\subsection{How Participants Used \system{} to Make Sense of Peer Data (RQ2)}\label{subsec:findings_exploration}

\vspace{1mm}
\noindent\textbf{Self-comparison often happened without explicitly placing the self on the chart.} The where-I-stand view~\revision{(Figure~\ref{fig:dive_in})} was broadly useful for self-evaluation. Fifteen of \revision{the} 18 participants described the view as useful \revision{in the post-session survey} (Figure~\ref{fig:usefulness}), and all 18 related themselves to at least one population distribution. Population distributions gave participants a broader reference point than the peers they encountered in daily life. U2-10 had been surrounded by people who slept four or five hours and, after seeing the broader distribution, concluded, ``\emph{I'm not\dots the outlier.}'' U1-3 valued being able to ``\emph{just see\dots a big picture}'' instead of comparing with one impressive person. U2-18 found peers had ``\emph{about the same screen time as I do}'' and called that realization ``\emph{kind of a relief.}''

\begin{figure*}[t]
    \centering
    \includegraphics[width=\textwidth]{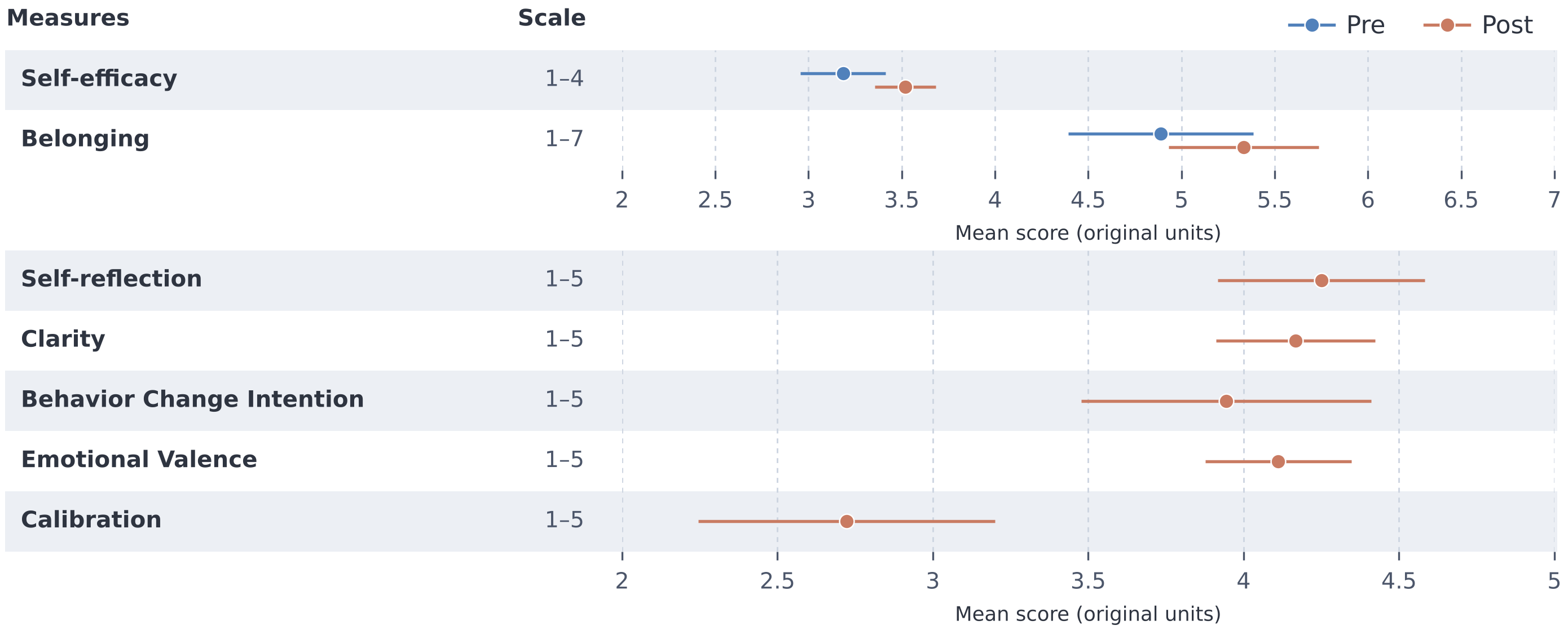}
    \caption{\textbf{Self-reported survey scores.}
Mean scores with 95\% confidence intervals. Top: pre/post self-efficacy and belonging. Bottom: post-session self-reflection, clarity, behavior change intention, emotional valence, and calibration. Scale ranges are shown beside each measure; comparisons should be made within measures. \revision{Calibration is the retrospective item ``Before today, how accurate was your sense of where you stood compared to other students?'' (1~=~very inaccurate, 5~=~very accurate), so lower values mean that participants judged their prior sense of where they stood as less accurate; 11 of 18 chose 2, one chose 3, and six chose 4.}}
    \label{fig:prepost}
    \Description{Survey results for 18 participants shown as mean scores with horizontal 95\% confidence intervals. The top panel compares pre- and post-session scores. Self-efficacy, measured on a 1--4 scale, increased from about 3.2 to 3.5. Belonging, measured on a 1--7 scale, increased from about 4.9 to 5.3. The bottom panel shows post-session ratings on 1--5 scales: self-reflection about 4.3, clarity about 4.2, behavior change intention about 4.0, emotional valence about 4.1, and calibration about 2.7. Because measures use different scale ranges, horizontal positions should not be compared directly across measures.}
\end{figure*}

An unexpected interaction pattern was that comparison often did not require explicit self-placement. Nine participants used the own-estimate overlay at least once, yet participants who did not use it still located themselves relative to the population. U1-3 pointed to the sleep \revision{duration} distribution and said, ``\emph{I fairly think that I'm here.}'' Participants frequently performed the comparison verbally or mentally rather than encoding themselves on the chart. Typicality, however, did not settle what participants should make of a behavior. After seeing that around seven hours of sleep was common, U2-8 immediately asked whether it ``\emph{might be healthier to have more sleep.}'' The distribution could answer whether a given behavior was unusual without also answering whether it was desirable.

\vspace{1mm}
\noindent\textbf{Solidarity came from seeing struggle unfold and recognizing it as shared.} Twelve participants rated seeing how others \mbox{struggled} as very or extremely useful before exploration, and 13 later described the solidarity view as useful (Figure~\ref{fig:usefulness}). All participants moved through the longitudinal sequence from stress trajectories to stressors and coping and then to later outcomes. The temporal trajectory gave participants more than a prevalence estimate. Stress peaks often led participants to explain \emph{why} they occurred. Several connected peaks to the academic calendar unprompted. U2-11, for example, linked an increase in stress to having to ``\emph{start\dots studying for your upcoming midterm}'' and called the overall pattern ``\emph{pretty relatable.}'' Participants used the trajectory to situate stress within recurring moments of college life, such as midterms and finals, rather than viewing it only as an individual experience.

The stressor and coping panels \revision{(Figure~\ref{fig:got-through}b)} provided another form of comparison. U2-9 valued seeing percentages attached to particular stressors, while U2-4 described the coping panel as ``\emph{the most important part of this survey.}'' These displays helped participants see that experiences or responses they associated with themselves also occurred among peers. Recognizing a response as shared did not require endorsing it. U2-11 found it useful to see that avoidance and distraction were common while simultaneously describing them as ``\emph{not the most healthiest way}'' to cope and arguing that ``\emph{at some point}'' the underlying problem had to be confronted. The useful inference was not necessarily ``\emph{this is what I should do,}'' but that other students responded in similar ways \revision{under pressure}.

\vspace{1mm}
\noindent\textbf{Role-model comparisons made alternative routines visible but often left the ``how'' unanswered.} Learning what worked for other students was initially attractive. Ten participants rated this purpose as very or extremely useful before exploration. Only four of them later described the role-model view as useful in the post-session survey (Figure~\ref{fig:usefulness}). The view made peer routines concrete. U2-9 liked seeing the routine ``\emph{right beneath my guess}'' because ``\emph{I can kind of compare}'' how other students functioned with how they imagined their own day. U2-18 would have wanted such a view before college to ``\emph{really figure out\dots what people are doing.}''

Yet seeing what peers did was often different from understanding how they achieved a desirable outcome. U1-7 examined high-GPA students and asked, ``\emph{what strategy did they use?}'' U2-10 said they obtained the least information from this view because ``\emph{schedules can vary a lot across different people,}'' and the display did not explain how to improve their own routine. U2-17 wanted  library study, homework, clubs, and other activities distinguished because the inferred categories did not show how a day was actually organized, echoing the measurement limitations reported in Section~\ref{subsec:findings_data}. \revision{Across the three views, nine participants read a group pattern as a cause or a reason to act, while 13 offered another explanation or questioned who was in a group, mostly unprompted, and six participants did both.  Table~\ref{tab:association_quotes} in Appendix~\ref{app:reasoning} gives examples of each pattern.}


\subsection{Participants Reported Reassurance, Reconsideration, and Mixed Intentions to Change (RQ3)}\label{subsec:findings_takeaways}

Post-session responses were generally positive but varied across outcomes (Figure~\ref{fig:prepost}). Mean self-efficacy increased from 3.19 to 3.52, while belonging also increased on average \revision{(from 4.89 to 5.33)}. Participants reported relatively high self-reflection, clarity, emotional valence, and behavior-change intention. \revision{Seventeen of the 18 felt better about their situation, 17 had a clearer sense of what to focus on, and 12 intended to change a daily habit. On the calibration item, 11 rated their prior} sense of where they stood \revision{as somewhat inaccurate, one chose neither, and six chose somewhat accurate}.

These responses were not uniform. Ten participants increased in self-efficacy and eight remained unchanged, while belonging increased for nine, remained unchanged for five, and decreased for four. \revision{The follow-up} interviews also showed different \mbox{takeaways}: some participants described reassurance or reduced self-doubt, some identified possible changes, and others felt that comparison reinforced what they were already doing. Thus, peer comparison could change how participants interpreted their situation without necessarily giving them a reason to change \revision{their behavior}.

\section{Discussion and Future Work}

\revision{We discuss the challenge of returning longitudinal peer data, the value of reassurance and reconsideration beyond behavior change, and what \system{}'s design choices imply for future peer-data systems}.

\subsection{Returning Peer Data Requires Richer Data and More Informative Representations}\label{subsec:discussion_data}

Participants appreciated access to a broader pool of prior students' experiences and the support \system{} provided for exploring these data. Yet they identified needs for richer data and clearer presentation.

\vspace{1mm}
\noindent\textbf{More contextual behavioral data and lived experiences can help students interpret peer data.} When exploring peer data, participants asked for information that the current dataset did not capture. For example, they asked for more detailed routines, course credits and course type, and more concrete accounts of how peers actually coped (Section~\ref{subsec:findings_data}). Nevertheless, they also recognized the privacy concerns involved in collecting such detailed information. Longitudinal sensing datasets are often designed around research questions about behavior and outcomes~\cite{wang2014studentlife,nepal2024capturing}, which may not anticipate the contextual information people later need when these data are returned for personal interpretation. Future work could conduct formative studies \revision{with students} before data collection to identify which behavioral context and lived experiences would be most useful for participant-facing exploration, and selectively collect this information while balancing its value against privacy \revision{risks, the burden on participants}, and sensing feasibility.

\vspace{1mm}
\noindent\textbf{Measures used to infer everyday behavior should reflect lived experiences.}
Participants sometimes found that inferred measures did not map  onto how they understood the underlying behavior. For example, \emph{study on campus} captured only part of what students considered studying, while screen time could not distinguish coursework, communication, or leisure (Section~\ref{subsec:findings_data}). Prior personal informatics work documents gaps between  tracked measures and users' interpretations of their activities~\cite{yang2015fitness,choe2014understanding}. When these measures are returned as descriptions of peers' daily lives, such gaps can affect what students believe they are learning from a comparison. This suggests that future systems should assess whether inferred measures support the everyday meanings implied by their labels, clearly communicate what is and is not captured, and incorporate more accurate inference or more contextual data when needed.

\vspace{1mm}
\noindent\textbf{Visualizations of everyday behavior should preserve temporal complexity without sacrificing clarity.}
Everyday behavior rarely unfolds as clean, sequential activities. People often switch among or interleave activities~\cite{gonzalez2004constant,czerwinski2004diary}, and smartphone use can consist of brief, repetitive checking episodes distributed throughout other activities~\cite{oulasvirta2012habits}. Aggregating these behaviors into broad time periods can make patterns easier to read, but can also obscure the temporal structure students need when trying to understand how peers actually organize their days. For example, an hour of screen time may reflect sustained use or many short episodes interspersed with studying and other activities (Section~\ref{subsec:findings_data}). Although \system{} can represent two overlapping activities, this remains a simplification of the multitasking and fragmented behavior common in daily life. Prior visualization work has explored ways to summarize temporal event sequences while preserving their timing and structure (e.g.,~\cite{wongsuphasawat2011lifeflow,brehmer2016timelines}). \revision{For a routine timeline, this suggests grouping repeated events into episodes~\cite{monroe2013temporal}, showing frequency alongside duration, and indicating sensing coverage.} The challenge is to calibrate the level of aggregation in the display to match the complex and scattered human behaviors of interest, which depends not only on interaction design but upstream data collection choices.

\subsection{Reassurance and Reconsideration Are Meaningful Outcomes of Peer-Data Exploration}

Many peer-comparison systems in personal informatics and behavioral interventions foreground behavior change, such as by presenting normative feedback or higher-performing peers to motivate improvement~\cite{neighbors2004targeting,arigo2020social,van2025unhealthy}. Our study shows peer data can also be useful when exploration does not lead to a new behavior. 

\vspace{1mm}
\noindent\textbf{Peer Data Can Support Reconsideration Without Prescribing Change.}
Participants sometimes entered the study with standards shaped by the peers they observed in daily life, such as friends who slept little or highly academic social circles (Section~\ref{subsec:findings_exploration}). Seeing a broader peer population could challenge these assumptions and shift the reference point against which participants judged themselves (Section~\ref{subsec:findings_takeaways}). This does not mean that a common behavior is necessarily healthy or appropriate. Instead, peer data can support an earlier stage of reflection by helping students reconsider the basis of a concern before deciding whether they want to act on it. Supporting this kind of reflection requires making the \mbox{reference} population both visible and interpretable while also avoiding representations that turn prevalence into normative guidance.

\vspace{1mm}
\noindent\textbf{Recognizing shared experiences can provide reassurance without endorsing behavior.}
Participants also found reassurance in seeing that others experienced similar stressors or coping responses, even when they did not consider those responses desirable (Sections~\ref{subsec:findings_exploration}, \ref{subsec:findings_takeaways}). This aligns with social comparison research showing that people may seek affiliation with others facing similar circumstances~\cite{wood1989theory,taylor1989social}. At the same time, seeing that a response is common does not mean that it is appropriate, reflecting the distinction between descriptive and injunctive norms~\cite{cialdini1990focus}. Recognizing that an experience is shared can be useful without implying that the response should be adopted or maintained. This \revision{matters most} for coping behaviors and other wellbeing data, where a sense of solidarity can easily be mistaken for a recommendation.

\vspace{1mm}
\noindent\textbf{Future peer-data systems should aim beyond behavior change and be evaluated over a longer term.}
Some participants considered changing their routines, while others reported reassurance, reconsidered an existing concern, or felt more confident in their current approach. HCI research has similarly treated reflection as broader than persuasion or immediate action~\cite{baumer2014reviewing,baumer2015reflective}. These responses did not necessarily move together, as a comparison could be informative or reassuring without increasing belonging. \revision{Part of this difference may stem from timescales. Reassurance and a clearer sense of where one stands are immediate responses to what a student sees, whereas belonging forms over longer periods, so a pre/post measure within one session says little about lasting change. As with behavior change~\cite{klasnja2011evaluate}, such outcomes are hard to establish in an early evaluation of a new system.} Future work should evaluate peer-data systems \revision{on} a broader set of outcomes beyond behavioral intention \revision{and should follow students across a term or longer}.

\subsection{Design Implications for Peer-Data Systems}\label{subsec:discussion_design}

\revision{We reflect on which of \system{}'s design choices (Table~\ref{tab:sketch_to_build}) worked as intended and derive four implications for peer-data tools.}

\vspace{1mm}
\noindent\revision{\textbf{Let users choose and revise whom they compare with and why.}
Questions form and change as people look at data~\cite{pirolli2005sensemaking,battle2023exactly}, yet most peer-data systems fix the group or purpose in advance (Section~\ref{subsec:related_work-wellbeing_data}). Students could start from any of six topics (\elemref{el:entry}), and participants' questions moved across them, as when a GPA-based group was inspected for sleep and stress.  Separating the reference group from the view~(\elemref{el:whowhy}) mattered for the same reason. Because the group persisted, a question about standing could become one about coping without starting over. Our study adds that the group changes with the question, as participants built and revised groups to probe the data (Section~\ref{subsec:findings_groups}). Hiding extreme values while selecting peers (\elemref{el:band}) serves the same end. Other tools could borrow this separation, a selection that persists across views, and cheap revision.  This bears on conversational assistants, which answer a question once asked, whereas participants' questions sometimes formed from what they saw. A model could still help students phrase a group or explain a measure while charts keep the data visible and checkable.}

\vspace{1mm}
\noindent\revision{\textbf{Tailor design choices to the purpose of data exploration.} People compare to evaluate themselves, to improve, and to feel less alone~\cite{wood1989theory,taylor1989social}, and each asks different things of the data, so one design cannot serve all. Self-evaluation asks little. We chose one measure per distribution (\elemref{el:stand}) over parallel coordinates~\cite{inselberg1985plane}, whose associations invite causal readings~\cite{xiong2019illusion}, and a single distribution was enough for participants to place themselves (Section~\ref{subsec:findings_exploration}). Self-improvement asks the most. A group's typical day beside the student's own sketch (\elemref{el:rolemodel}) is the right direction, as it turns an outcome into something concrete. But an averaged day is no single student's day and does not show how peers arrived at it, and upward comparison motivates only when the target appears attainable~\cite{lockwood1997superstars}. This may be why the purpose participants most wanted was the one \system{} served least. Designs need finer data (Section~\ref{subsec:discussion_data}), the range of routines in a group, and peers' own accounts. For solidarity, seeing similar others succeed through sustained effort raises people's belief that they can too~\cite{bandura1994self}, and framing adversity as common and transient has improved students' outcomes~\cite{waltonBriefSocialBelongingIntervention2011}, whereas struggle shown alone invites only downward comparison~\cite{wood1989theory}. The view follows this arc from struggle through persistence to outcomes (\elemref{el:solidarity}), and participants saw peers' coping as shared without treating it as advice. We acknowledge that its dual-axis chart can confuse viewers about which axis a series belongs to, and apparent correspondence depends on the scales~\cite{isenberg2011study}. We colored each axis and fixed its scale, and future systems should either test or replace such charts.}

\vspace{1mm}
\noindent\revision{\textbf{Provide context to support users' reasoning about peer data.} Accurately interpreting peer data needs context about the people behind it~\cite{armstrong2014visualizing}. \system{} shows who is in the group (\elemref{el:cues}) and offers finer measures (\elemref{el:submeasures}), and this context helped participants offer other explanations for a difference (Section~\ref{subsec:findings_exploration}). Yet it has two limits. It cannot supply what the data lack, such as comparisons that hold a factor fixed. In our dataset, a gap in daily steps between GPA groups vanished within the same year. It also did not prevent causal readings, as prior work predicts~\cite{xiong2019illusion}, and some student questions are causal. Descriptive context is necessary but not sufficient, so future systems could add comparisons with similar peers and scaffold causal questions with causal models or narratives~\cite{zhang2025causalchat,choudhry2021once}.}

\vspace{1mm}
\noindent\revision{\textbf{Use prompts and guidance to improve engagement, discoverability, and self-reflection.} Peer data helps only if students engage with it, relate it to their own experience~\cite{baumer2014reviewing,fleck2010reflecting}, and find the features to do so. Support worked when it sat in the path of exploration. Participants gave estimates before seeing peer data (\elemref{el:elicitation}), sketched their day before a group's routine, and used tours once these opened automatically with live demonstrations (\elemref{el:tours}). Support that asked for a separate step did not. Saved figures (\elemref{el:save}) were rarely revisited, as reflection had happened during exploration, and the estimate marker was often skipped, yet participants placed themselves (Section~\ref{subsec:findings_exploration}). Other tools should place prompts and demonstrations in exploration and keep reflection steps optional.}

\section{Limitations}

Our study has several limitations. First, this was a single-session exploratory study without a control condition, \revision{so} we cannot attribute pre/post differences causally to \revision{\system{}, tell whether they persist, or separate the effect of student-directed group construction from access to peer data}. Second, generalizability is limited by the historical dataset, institutional differences between the formative and main studies, an evaluation sample concentrated in computing majors, \revision{and the exclusion of} students scoring 6 or above on the PHQ-4, for whom peer comparison may function differently. Third, students' estimates of their own behaviors may be affected by recall or self-perception bias. Fourth, requiring at least five student\revision{-terms} per reference group reduces but does not \revision{remove} privacy risks from repeated or overlapping queries.  \revision{Fifth, \system{} presents descriptive summaries and was not designed to support causal reasoning, though some participants drew causal conclusions. Sixth, we did not compare \system{} with an LLM-based conversational assistant. Seventh, \system{} shows group size but no uncertainty around group values}. Finally, the moderator occasionally clarified measure definitions \revision{and pointed out mismatched free-text group}, minor prototype changes occurred across sessions, \revision{and only} one researcher \revision{coded the qualitative data, with themes reviewed by} the research team.
\section{Conclusion}

In this paper, we introduce \system{}, a student-directed system for exploring longitudinal peer data to support self-evaluation, self-improvement, and solidarity. Through formative interviews and an exploratory study, we found students valued access to less-visible aspects of peer life, while identifying needs for richer contextual data and clearer representations of everyday behavior. Peer-data exploration helped participants reconsider their own reference points \revision{(11 of 18 judged their prior sense somewhat inaccurate)}, recognize shared experiences, and sometimes consider behavioral changes. These findings highlight the promise and challenges of returning longitudinal data to students and suggest that peer-data systems can support meaningful reflection beyond behavior change.


\begin{acks}
We sincerely thank the anonymous reviewers for their constructive feedback. We also thank all study participants for taking part in our study. We are grateful to Michael Xieyang Liu for discussions on sensemaking, to Pooja Vegesna and Abani Ahmed for help with the pilot studies, and to Krisha Mehta, Arna Woemmel, Jingchao Fang, Jiayin Zhi, and Grace Li for feedback on interface testing.
\end{acks}

\bibliographystyle{ACM-Reference-Format}
\bibliography{main} 

\appendix
\section{Formative Interview Guide}\label{app:formative_guide}
\vspace{1mm}
{\noindent\textbf{Part 1: How students think about wellbeing and behavioral signals.}\par}
\begin{itemize}
    \item Think about a time when things were going relatively well for you academically. What was your day-to-day life like during that time?
    \item Now think about a time when things felt harder or more overwhelming academically. What changed in your daily routines or behaviors? Was that before, during, or after that period? (E.g., sleep or schedule, studying patterns, social interaction, phone usage, or physical activities.)
    \item When things start to feel off academically, do you notice any behavioral changes that tend to happen first?
    \item Are there any patterns or sequences you've noticed? (E.g., one change leading to another, gradual vs. sudden change, thresholds such as ``after a few bad days.'')
\end{itemize}

\noindent\textbf{Part 2: Which behavioral data and representations support sensemaking.} The interviewer first showed an example figure of behavioral sensing data (e.g., sleep, screen time, steps); no peer data or mockups were shown.
\begin{itemize}
    \item How would you make sense of this data? For example, which data do you think might be relevant to well-being?
    \item If this were your data, which parts would you pay attention to?
    \item Is there any data you'd probably ignore or find unhelpful?
    \item Given this data, what related information would you be interested to learn? (E.g., trends over time vs. individual days, changes relative to your usual patterns vs. absolute levels, weekdays vs. weekends, single signals vs. multiple signals together.)
    \item Do you think fine-grained views of behavioral data would be helpful for understanding your well-being? For example, splitting a day into different time periods, such as morning, afternoon, evening, and night.
    \item If a tool showed connections between certain behaviors and well-being, which kinds of behaviors do you think would feel more feasible for you to change or experiment with? Why?
\end{itemize}

{\noindent\textbf{Part 3: Comparison, similarity, and acceptability.}\par}
\begin{itemize}
    \item What do you think about seeing anonymized behavioral patterns from other students?
    \item What would you hope to gain from seeing those patterns? (E.g., reassurance, ideas for coping, reflection, something else.)
    \item Would you be interested in seeing data from students who were similar to you? Why or why not?
    \item If yes, what would similarity mean to you in this context? (E.g., similar routines or schedules, similar backgrounds such as gender or race, similar stages in the term.)
    \item Are there any other students you are interested in seeing their data?
\end{itemize}

{\noindent\textbf{Closing reflection.}\par}
\begin{itemize}
    \item Do you have any concerns about using this kind of behavioral data or tools like this? If so, could you tell me more about them?
    \item Is there anything else you think we should consider when designing tools that use behavioral data to support students? Is there anything important we didn't talk about today?
\end{itemize}

\begin{table*}[b]
\centering
\small
\caption{\textbf{Criteria used to screen candidate variables.} A variable had to pass all three gateway criteria. The additional criterion kept a variable that a formative participant had asked for, even when its coverage fell below the threshold in Section~\ref{subsubsec:var_selection}.}
\label{tab:selection_criteria}
\Description{Table of four screening criteria. Three gateway criteria: data sufficiency, interpretability to students, and relevance to wellbeing, academics, or college life. One additional criterion: whether a formative participant asked for the variable.}
\tblbands\renewcommand{\arraystretch}{1.45}
\begin{tabular}{B{0.09\textwidth}L{0.2\textwidth}L{\dimexpr0.71\textwidth-6\tabcolsep\relax}}
\toprule
\textbf{Type} & \textbf{Criterion} & \textbf{A variable passes when} \\
\midrule
\rowcolor{tblbandA}Gateway & Data sufficiency & It meets the coverage thresholds in Section~\ref{subsubsec:var_selection} and is neither ambiguous nor redundant with another variable. \\
\tblrowline
\rowcolor{tblbandA}Gateway & Interpretability to students & It can be described in one or two plain sentences and corresponds to a concrete behavior or experience. \\
\tblrowline
\rowcolor{tblbandA}Gateway & Relevance & It relates to mental health and wellbeing, academic performance, or college life. \\
\tblgroupgap
\rowcolor{tblbandD}Additional & Participant-driven inclusion & At least one formative participant asked for it. This overrides the interpretability and relevance criteria and, for four variables, the coverage threshold. \\
\bottomrule
\end{tabular}
\end{table*}
\begin{figure*}[b]
  \centering
  \captionsetup[subfloat]{justification=justified,singlelinecheck=false}
  \subfloat[Overview tour, step 1 of 8: \emph{Select a group}. The tour brushes a sleep range, and the sidebar fills in with the group's size and traits.\label{fig:tour_select}]{\includegraphics[width=0.325\textwidth]{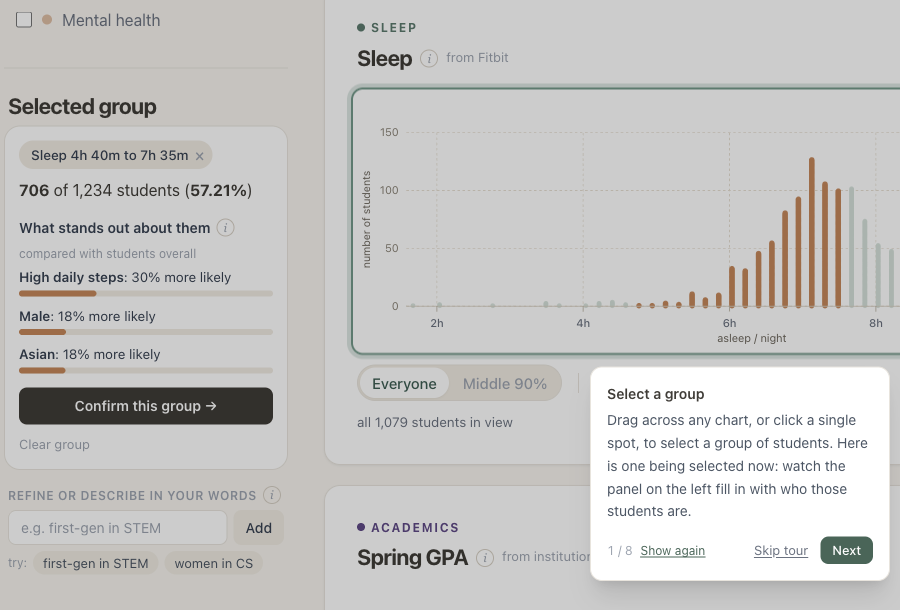}}\hfill
  \subfloat[Where-I-stand tour, step 2 of 3: \emph{Compare with everyone else}. The tour toggles the dimmed population back into view.\label{fig:tour_compare}]{\includegraphics[width=0.325\textwidth]{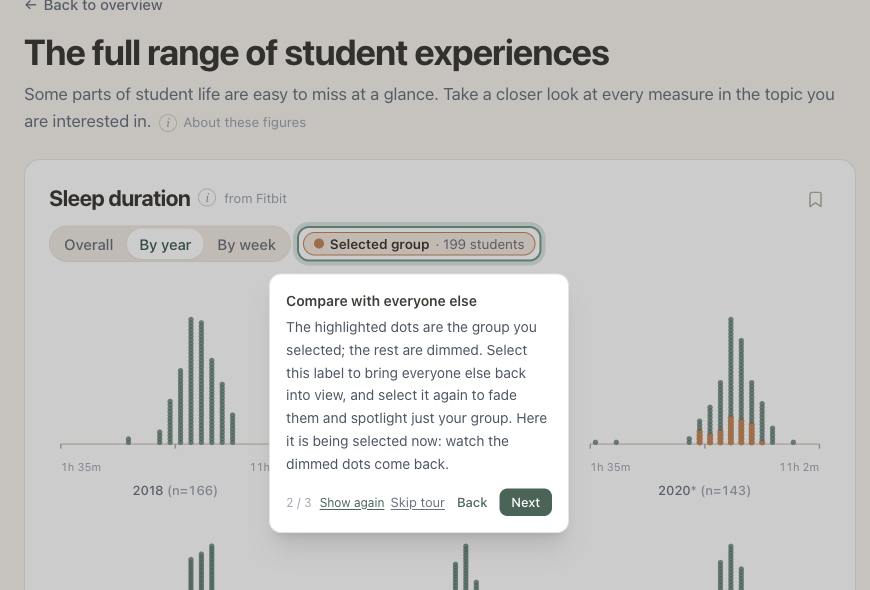}}\hfill
  \subfloat[Role-model tour: \emph{Sketch your own day}. A block is added and stretched to show the sketch gestures.\label{fig:tour_sketch}]{\includegraphics[width=0.325\textwidth]{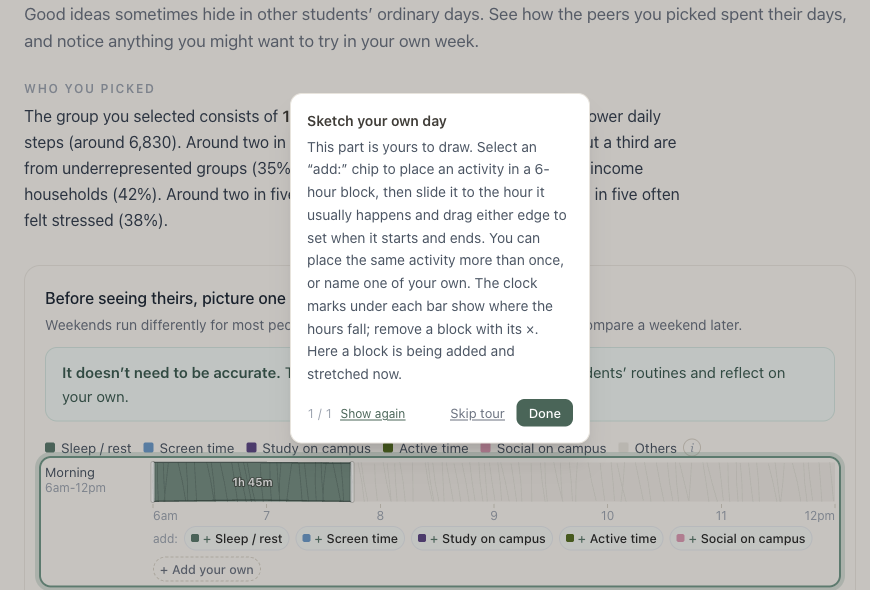}}
  \caption{\textbf{Representative guided-tour steps.} Each step dims the page, highlights one control, explains it in a card, and demonstrates the interaction live. Demonstrations are undone when the tour closes. Screenshots are from the final study build.}
  \Description{Three screenshots of SEEN with a guided-tour card. (a) A sleep histogram with a brushed range highlighted in orange, the group sidebar filled in, and a card titled Select a group. (b) Per-year sleep histograms with the selected group in orange and a card titled Compare with everyone else. (c) The sketch-your-day strip with a demonstration block and a card titled Sketch your own day.}
  \label{fig:guided_tours}
\end{figure*}

\section{Variable Selection}\label{app:variables}
Table~\ref{tab:selection_criteria} lists the criteria described in Section~\ref{subsubsec:var_selection}. Table~\ref{tab:variable_list} summarizes coverage of the measures \system{} shows. Four variables were retained per participants' requests in the formative study (asterisks in the table). Each student's term value averages the days with data, and missing values are not imputed. Daily steps require at least five worn days, and class attendance excludes days with no detected class time. Each chart reports the number of students with data.

\begin{table*}[t]
\centering
\small
\caption{\textbf{Measures displayed in \system{}, how they are derived, and their coverage at screening.} Measures are grouped by interface topic. Coverage is the percentage of student-days with non-missing values; for GPA, it is the percentage of the 1,234 student-terms with a recorded value. An asterisk marks measures below the 50\% threshold (Section~\ref{subsubsec:var_selection}).}
\label{tab:variable_list}
\Description{Table listing the measures shown in SEEN by topic, with the data each is derived from and its coverage. Sleep measures come from Fitbit sleep records with 65 percent coverage, plus a self-reported tiredness item. Physical activity measures come from Fitbit and smartphone data with coverage between 44 and 74 percent. Social connection uses two self-report items and time on incoming and outgoing phone calls. Screen time uses phone interaction minutes and unlocks. Academics uses time at campus study places, class attendance, course load, and grade point average. Mental health and college experiences use self-reports. Reference-group attributes are demographic variables.}
\tblbands\renewcommand{\arraystretch}{1.106}
\begin{tabular}{@{}B{0.13\textwidth}L{0.2\textwidth}L{\dimexpr0.58\textwidth-6\tabcolsep\relax}L{0.09\textwidth}@{}}
\toprule
\textbf{Topic} & \textbf{Measure} & \textbf{Derived from} & \textbf{Coverage} \\
\midrule
\tblshade Sleep & Sleep duration & Fitbit: minutes asleep & 65\% \\
\tblshade  & Sleep efficiency & Fitbit: efficiency score of the sleep episode (0--100) & 65\% \\
\tblshade  & Night wake-ups & Fitbit: number of wake-ups during the night & 65\% \\
\tblshade  & Restless sleep & Fitbit: number of restless periods & 65\% \\
\tblshade  & Time awake & Fitbit: minutes awake during the sleep episode & 65\% \\
\tblshade  & Daytime tiredness & Self-report: how tired the student felt on waking (0--4) & $\geq$70\% \\
Physical activity & Daily steps & Fitbit: step count; requires at least five days of wear & 72\% \\
 & Active time & Fitbit and smartphone: minutes in which the student is moving & 73\% \\
 & Sedentary duration & Fitbit: sitting periods & 72\% \\
 & Indoor walking & Smartphone: minutes walking or running inside campus buildings & 44\%* \\
 & Outdoor walking & Smartphone: distance traveled outdoors & 74\% \\
 & Total traveled distance & Smartphone location: total distance traveled & 74\% \\
\tblshade Social connection & Perceived social connection & Self-report: how connected the student felt the previous day (0--4) & $\geq$70\% \\
\tblshade  & Desire to connect & Self-report: how much the student would like to interact more socially (0--4) & $\geq$70\% \\
\tblshade  & Time on phone calls & Smartphone: combined duration of incoming and outgoing calls & 51\% \\
Screen time & Phone screen time & Smartphone: minutes of phone interaction per day & 74\% \\
 & Phone unlocks & Smartphone: unlock events per minute & 74\% \\
\tblshade Academics & Study time on campus & Smartphone location: minutes at campus study places & 74\% \\
\tblshade  & Class attendance & Smartphone location and course schedule: percentage of time at the correct teaching buildings where the classes were held during the class period; number of classes attended & 37\%*; 45\%* \\
\tblshade  & Course load & Number of courses in the term & 45\%* \\
\tblshade  & Winter and spring GPA & Academic records & 78\%; 77\% \\
Mental health & Perceived stress & Self-report: four-item Perceived Stress Scale; a single-item stress rating remains only in the weekly bars of the solidarity view & $\geq$70\% \\
 & Anxiety and depression & Self-report: PHQ-4 and its two subscales & $\geq$70\% \\
 & Loneliness & Self-report: a single check-in item, shown in bands & $\geq$70\% \\
 & Mood & Self-report: a negative-affect composite and a separate positive-affect measure & $\geq$70\% \\
\tblshade College experiences & Stressors; coping strategies & Self-report: type of current stress; strategies used to cope & $\geq$70\% \\
\tblshade  & Unfair treatment & Self-report: cause, type, source, and setting & $\geq$70\% \\
\tblshade  & Substance use & Self-report: alcohol, stimulants, and other drugs (yes/no) & $\geq$70\% \\
\tblshade  & Open-ended responses & Self-report: best part of the day; worst part of the day; ``other'' stressor, coping strategy, and activity; and ``other'' source, setting, and coping for unfair treatment & N/A \\
Group attributes & Demographic and background attributes & Self-report: major, household income, first-generation status, disability, gender, race, sexual orientation, age, housing, and international status & $\geq$70\% \\
\bottomrule
\end{tabular}
\end{table*}

\section{Onboarding and  Tours}\label{app:onboarding}

Participants' introduction to the interface came from \system{} itself (Section~\ref{subsec:procedure}). After the onboarding screens (Figure~\ref{fig:onboarding}), the overview tour walks through eight steps, each with a short explanation and a demonstration:
\begin{enumerate}
    \item \emph{Select a group}: drag across a chart or click a single value to select a group of students.
    \item \emph{Confirm and choose where to go next}: confirming a group opens three ways to explore it further, with more detail on the selected topics, what the group's days look like, and how they got through the term.
    \item \emph{Describe a group}: describe a group in your own words; an example is typed into the field and added. A description narrows the current group, which then has to be confirmed again before the comparison views open.
    \item \emph{One picture, or year over year}: view all six years combined or one year at a time.
    \item \emph{Full range or middle 90\%}: narrow a chart to the middle 90\% when extreme values compress it.
    \item \emph{Understand the measures}: open the information icon to see what a measure means and where it comes from.
    \item \emph{Save a figure}: save a chart for the final reflection.
    \item \emph{Review your saved figures}: saved figures collect in one place and can be reviewed at any time from an icon.
\end{enumerate}
The where-I-stand view has a three-step tour (\emph{Select features to compare}, \emph{Compare with everyone else}, and \emph{Look at one year}). The role-model view has two one-step tours, \emph{Sketch your own day} and \emph{Open a day block}. The solidarity view has no tour. Tours can be skipped and reopened.  Figure~\ref{fig:guided_tours} shows three example steps.

\section{Validation of the Free-Text Matcher}\label{app:llm_validation}


Table~\ref{tab:llm_validation} reports the two rounds of tests summarized in Section~\ref{subsec:llm_validation}, and Table~\ref{tab:matcher_errors} breaks down the kinds of silent mismatch.

\textbf{Test descriptions and scoring.} Round~1 had 61 descriptions and round 2 had 60, with three in both rounds. Round~1 included the interface's five example prompts and one participant's description recovered from a session recording, as typed text is not stored. A researcher wrote the other 55, and an LLM generated the round 2 descriptions. For each description, we pre-specified the expected filters, acceptable alternatives, and any requested attribute not in the dataset. For round 2, two LLM labelers assigned the expected filters independently and agreed on 57 of 60. The three disagreements were classed as ambiguous, and either reading was accepted.

\begin{table*}[t]
\centering
\small
\caption{\textbf{Results of two rounds of tests of the free-text matcher}. Each row is one kind of test description, and the numbers count descriptions. In the first two outcomes, no wrong group is shown without notice, because the matcher applied the right filters (\emph{as expected}) or told the student which phrase it could not include (\emph{safe failure}). A \emph{silent mismatch} is an error, as the group changed in a way the student was not told about. Table~\ref{tab:matcher_errors} breaks these errors down by kind.}
\label{tab:llm_validation}
\Description{Table of matcher test results in two rounds. Round 1 tested 61 descriptions: 36 as expected, 16 safe failures, 52 successful in total (85 percent), and 9 silent mismatches (15 percent). Round 2 tested 60 descriptions: 35 as expected, 11 safe failures, 46 successful in total (77 percent), and 14 silent mismatches (23 percent). Both rounds together: 121 descriptions, 71 as expected, 27 safe failures, 98 successful (81 percent), and 23 silent mismatches (19 percent). Rows within each round break the counts down by kind of description: example chips, a participant's description, paraphrases and misspellings, combined attributes, ambiguous terms, and attributes the dataset does not contain.}
\tblbands\renewcommand{\arraystretch}{1.1}\setlength{\tabcolsep}{4pt}
\begin{tabular}{L{0.34\textwidth}L{0.262\textwidth}ccccc}
\toprule
 & & & \multicolumn{3}{c}{\textbf{No wrong group shown}} & \textbf{Error} \\
\tblspanrules
\textbf{Kind of description} & \textbf{Example} & \textbf{Tested} & \makecell{\textbf{As}\\\textbf{expected}} & \makecell{\textbf{Safe}\\\textbf{failure}} & \textbf{Total} & \makecell{\textbf{Silent}\\\textbf{mismatch}} \\
\midrule
\rowcolor{tblbandA}\textbf{Round 1} & & & & & & \\
\tblrowline
\rowcolor{tblbandA}Example chips offered by the interface & ``women in CS'' & 5 & 4 & 0 & 4 & 1 \\
\tblrowline
\rowcolor{tblbandA}Typed by a study participant & ``introvert'' & 1 & 1 & 0 & 1 & 0 \\
\tblrowline
\rowcolor{tblbandA}Paraphrases and misspellings of supported attributes & ``comp sci majors'' & 21 & 10 & 9 & 19 & 2 \\
\tblrowline
\rowcolor{tblbandA}Two or more attributes combined & ``black students living in the dorms'' & 14 & 8 & 2 & 10 & 4 \\
\tblrowline
\rowcolor{tblbandA}Ambiguous terms & ``struggling students'' & 9 & 3 & 5 & 8 & 1 \\
\tblrowline
\rowcolor{tblbandA}Attributes the dataset does not contain & ``varsity athletes'' & 11 & 10 & 0 & 10 & 1 \\
\tblrowline
\rowcolor{tblbandA}\textbf{Round 1 total} & & \textbf{61} & \textbf{36} & \textbf{16} & \textbf{52 (85\%)} & \textbf{9 (15\%)} \\
\tblgroupgap
\rowcolor{tblbandC}\textbf{Round 2} & & & & & & \\
\tblrowline
\rowcolor{tblbandC}Paraphrases and misspellings of supported attributes & ``commuters'' & 12 & 6 & 6 & 12 & 0 \\
\tblrowline
\rowcolor{tblbandC}Two or more attributes combined & ``low income first gen kids'' & 27 & 13 & 4 & 17 & 10 \\
\tblrowline
\rowcolor{tblbandC}Ambiguous terms & ``freshmen who felt homesick'' & 3 & 1 & 1 & 2 & 1 \\
\tblrowline
\rowcolor{tblbandC}Attributes the dataset does not contain & ``student parents'' & 18 & 15 & 0 & 15 & 3 \\
\tblrowline
\rowcolor{tblbandC}\textbf{Round 2 total} & & \textbf{60} & \textbf{35} & \textbf{11} & \textbf{46 (77\%)} & \textbf{14 (23\%)} \\
\tblgroupgap
\textbf{Both rounds} & & \textbf{121} & \textbf{71} & \textbf{27} & \textbf{98 (81\%)} & \textbf{23 (19\%)} \\
\bottomrule
\end{tabular}
\end{table*}

\begin{table*}[t]
\centering
\small
\caption{\textbf{Silent mismatches by kind.} The 23 errors in Table~\ref{tab:llm_validation} (9 in round 1, 14 in round 2) fall into three kinds. Each row says what the matcher did, how often it happened in each round, and gives one example from the test descriptions it mishandled.}
\label{tab:matcher_errors}
\Description{Table of the three kinds of silent mismatch. Wrong filter: 5 in round 1 and 6 in round 2. Unsupported part not mentioned: 2 in round 1 and 7 in round 2. Supported part dropped: 2 in round 1 and 1 in round 2. Each row has one example description and what the matcher did with it.}
\tblzebra\renewcommand{\arraystretch}{1.12}
\begin{tabular}{@{}B{0.15\textwidth}L{0.3\textwidth}ccL{0.349\textwidth}@{}}
\toprule
\textbf{Kind} & \textbf{What the matcher did} & \textbf{Round 1} & \textbf{Round 2} & \textbf{Example} \\
\midrule
\rowcolor{rowgray}Wrong filter & Applied a filter that the description did not ask for & 5 & 6 & ``students who work 20 hrs a week'' selected students aged 20 \\
Unsupported part not mentioned & Applied the part it could match and did not say that another part is not in the data & 2 & 7 & ``first gen students on the football team'' selected first-generation students and did not say that team membership is not in the data \\
\rowcolor{rowgray}Supported part dropped & Left out an attribute that the dataset does contain, without saying so & 2 & 1 & ``first gen psych majors who sleep under 6 hours'' left out the major \\
\bottomrule
\end{tabular}
\end{table*}
\begin{table*}[t]
\centering
\small
\caption{\textbf{Changes made to \system{} between evaluation sessions.} Each row lists what changed after that session and the type of change. Each change stayed in place for all later sessions, so each participant saw the version current at their session.}
\label{tab:rite_changes}
\Description{Table listing the changes made to SEEN by the session after which each was made, with the type of each change. After session 1, the landing-page headline and text (wording). After session 3, entries into the comparison views added to the logs, with nothing visible changed (logging only). After session 4, guided tours redesigned to open automatically and demonstrate brushing live, saved-figure cards labeled with the group, and free-text matching rules added for names of majors (onboarding, usability, free-text matching). After session 5, sketch editing and labels saying which bar is the student's sketch and which is the group's (usability). After session 9, the topic list kept in a fixed order (navigation). After session 10, a sensing-limitation note added to the role-model view, a sketch that can be reopened after the group's routine is revealed, and one defect fixed (wording, new feature, defect).}
\tblzebra
\begin{tabular}{@{}B{0.07\textwidth}L{\dimexpr0.73\textwidth-4\tabcolsep\relax}L{0.2\textwidth}@{}}
\toprule
\textbf{After session} & \textbf{What changed} & \textbf{Type} \\
\midrule
\rowcolor{rowgray}1 & Landing-page headline and text & Wording \\\tblsep
3 & Entries into the comparison views, previously missed, added to the logs; nothing visible changed & Logging only \\\tblsep
\rowcolor{rowgray}4 & Guided tours redesigned to open automatically and demonstrate brushing live. Saved-figure cards labeled with the group. Free-text matching rules added for names of majors (e.g., Social Sciences, Natural Sciences) & Onboarding; usability; free-text matching \\\tblsep
5 & Sketch editing (shared edges, drag to reorder). Labels saying which bar is the student's sketch and which is the group's & Usability \\\tblsep
\rowcolor{rowgray}9 & Topic list kept in a fixed order; drag-to-reorder for topics removed & Navigation \\\tblsep
10 & Sensing-limitation note added to the role-model view (Section~\ref{subsec:system_ui}). Sketch can be reopened after the group's routine is revealed. One defect fixed & Wording; new feature; defect \\
\bottomrule
\end{tabular}
\end{table*}

\section{Changes Made to \system{} Between Evaluation Sessions}\label{app:rite}

We revised \system{} between sessions following the \gls{rite} method (Section~\ref{subsec:study_design}). Table~\ref{tab:rite_changes} lists each change by the session it followed, and most were fixes to navigation, wording, and usability.

\section{Survey Items}\label{app:surveys}

\noindent\textbf{Screening survey.} To be eligible, participants had to complete the screening survey and score below 6 on the PHQ-4.
\begin{itemize}
    \item PHQ-4: Over the last two weeks, how often have you been bothered by the following? (0~=~Not at all, 1~=~Several days, 2~=~More than half the days, 3~=~Nearly every day)
    \begin{itemize}
        \item Feeling nervous, anxious, or on edge.
        \item Not being able to stop or control worrying.
        \item Feeling down, depressed, or hopeless.
        \item Little interest or pleasure in doing things.
    \end{itemize}
    \item How would you describe your current college experience?
    \begin{itemize}
        \item I'm managing well overall.
        \item I'm doing okay but facing some challenges (please specify).
        \item I'm struggling quite a bit (please specify).
        \item I'm finding college very difficult right now (please specify).
    \end{itemize}
    \item When you think about how you're doing as a college student, what are you most curious about? (Select all that apply)
    \begin{itemize}
        \item How my habits and experiences compare to other students like me.
        \item What strategies or routines other successful students use that I could try.
        \item Whether other students have faced similar struggles and gotten through them.
        \item I'm not sure.
    \end{itemize}
    \item Right now, what feels most useful to you? (1~=~Not at all useful, 2~=~Slightly useful, 3~=~Moderately useful, 4~=~Very useful, 5~=~Extremely useful)
    \begin{itemize}
        \item Knowing where I stand relative to other students.
        \item Seeing what habits or routines work well for other students.
        \item Knowing that other students have faced similar struggles and come out okay.
    \end{itemize}
    \item Demographics
    \begin{itemize}
        \item What is your current academic year? (First year, Second year, Third year, Fourth year, Fifth year or beyond)
        \item What is your primary field or major?
        \item What is your gender? (Male, Female, Non-binary / Third gender, Prefer to self-describe (please specify), Prefer not to respond)
        \item How do you identify yourself (select all that apply)? (Alaska Native, American Indian, Asian, Black/African American, Hispanic/Latino, Native Hawaiian or Other Pacific Islander, White, Another race or ethnicity not listed here (please specify), Prefer not to respond)
        \item Do you identify yourself as a first-generation college student, i.e., your parents did not complete a four-year college or university degree? (Yes, No, Not sure, Prefer not to respond)
        \item How would you describe your disability/ability status (select all that apply)? (I do not have any disability or impairment, I identify as disabled (e.g., physical, learning, or mental disabled), I have a chronic health concern but do not identify as disabled, I am registered with Disability Resources for Students (DRS), Prefer not to respond)
    \end{itemize}
\end{itemize}

\noindent\textbf{Pre- and post-session items.} Participants completed these items privately before and after exploration.
\begin{itemize}
    \item State self-efficacy (1~=~Not at all true, 2~=~Hardly true, 3~=~Moderately true, 4~=~Exactly true; mean of three items, adapted from~\cite{schwarzer1995generalized}):
    \begin{itemize}
        \item I feel confident about my ability to manage my college life.
        \item I feel capable of making positive changes to my daily habits if I wanted to.
        \item I believe that students with similar circumstances to mine can succeed academically and personally.
    \end{itemize}  
    \item Sense of belonging (1~=~Strongly disagree, 2~=~Disagree, 3~=~Somewhat disagree, 4~=~Neither agree nor disagree, 5~=~Somewhat agree, 6~=~Agree, 7~=~Strongly agree; mean of three items, adapted from~\cite{walton2007question}):
    \begin{itemize}
        \item I belong at this university.
        \item My experience as a college student is similar to other students.
        \item When things are difficult at college, I wonder whether I really belong here. (reverse-scored)
    \end{itemize}  
\end{itemize}

{\noindent\textbf{Post-session only.}}\par
\begin{itemize}
    \item Self-reflection (1~=~Strongly disagree, 2~=~Slightly disagree, 3~=~Neutral, 4~=~Slightly agree, 5~=~Strongly agree; mean of two items, adapted from~\cite{bentvelzen2021development,kember2000development}):
    \begin{itemize}
        \item Exploring this data made me think differently about my own situation as a college student.
        \item This tool helped me understand something about myself I hadn't considered before.
    \end{itemize} 
    \item Clarity (1~=~Strongly disagree, 5~=~Strongly agree, adapted from~\cite{campbell1996self}): \begin{itemize}
        \item Based on what I saw today, I have a clearer sense of what I want to focus on for my own well-being and college life.
    \end{itemize}
    \item Behavior change intention (1~=~Strongly disagree,  5~=~Strongly agree, adapted from~\cite{behavioralintentions,ajzen2006constructing}): 
    \begin{itemize}
        \item I intend to make at least one change to my daily habits based on what I learned today.
    \end{itemize}
    \item Emotional valence (1~=~Much worse, 2~=~A bit worse, 3~=~Moderately, 4~=~A bit better, 5~=~Much better, adapted from~\cite{russell1980circumplex,bradley1994measuring} ): 
    \begin{itemize}
        \item Overall, seeing this data made me feel
    \underline{\hspace{0.6cm}} about my situation as a college student.
    \end{itemize} 
    \item Calibration (1~=~Very inaccurate, 2~=~Somewhat inaccurate, 3~=~Neither accurate nor inaccurate, 4~=~Somewhat accurate, 5~=~Very accurate, adapted from~\cite{kruger1999unskilled}): 
    \begin{itemize}
        \item Before today, how accurate was your sense of where you stood compared to other students? 
    \end{itemize}
    \item Which view(s) did you find useful (select all that apply): 
    \begin{itemize}
        \item How my habits and experiences compare to other students like me (Dive into selected topics).
        \item Strategies or routines other successful students used (Learn from their routines).
        \item What other students have faced and how they got through them (See how they got through).
        \item None of them was useful for me.
    \end{itemize}
\end{itemize}

\section{Evaluation Session Script and Interview Guide}\label{app:session_script}

The session moderator followed this script (Section~\ref{subsec:procedure}) and probed the interview topics listed at the end as they came up.

\vspace{1mm}
{\noindent\textbf{Introduction and consent.}\par}
\begin{itemize}
    \item The bigger picture: helping students better navigate college life.
    \item What we're building: a tool that lets college students explore data about how past students lived, felt, and did in school.
    \item What we want to learn: how students make sense of this data, including what's useful, what's confusing, and how it feels to explore.
    \item Your role: your honest reactions today directly shape how we design it.
    \item Today's session will last around 75--90 minutes. The session will be screen and audio recorded. If at any point you prefer not to be recorded, please let me know.
    \item There are no right or wrong answers. We're interested in your experiences and perspectives.
    \item Do we have your consent to begin recording and start the session?
\end{itemize}

{\noindent\textbf{Pre-session survey.}\par}
\begin{itemize}
    \item A short survey. The link is in the Zoom chat.
    \item Your answers stay private. Please stop sharing your screen while you respond. I'll turn off audio and video to avoid observation bias.
    \item Let me know once you've submitted.
\end{itemize}

{\noindent\textbf{Open-ended exploration.}\par}
\begin{itemize}
    \item You'll explore the tool, a website showing how 1,200+ college students lived their day-to-day lives.
    \item Six years of data, collected at a U.S. university with students' consent.
    \item Everything is aggregated and anonymized. None of it is your data.
    \item The data come from weekly and quarterly surveys that students answered during the school year, from phones and fitness trackers in the background, and from academic outcomes in university records.
    \item As you explore, please think aloud. Say what you're noticing, thinking, and feeling as you go.
\end{itemize}

{\noindent\textbf{Post-session survey.}\par}
\begin{itemize}
    \item One more short survey. The link is in the Zoom chat.
    \item Your answers stay private. Please stop sharing your screen again while you respond.
    \item Let me know once you've submitted.
\end{itemize}

\begin{table*}[t]
\centering
\small
\caption{\textbf{How participants reasoned about differences between groups.} Each row is one participant's example.}
\label{tab:association_quotes}
\Description{Table of twelve examples of how participants reasoned about differences between groups, in four patterns, giving the participant and what they said or did. Treating a group-level pattern as a reason to act: U1-5 wants to call people more because calls were associated with lower stress, although a summary they had read aloud said the data cannot show cause, and U2-18 would sleep more if students with higher GPAs sleep longer. Explaining a difference without evidence: U2-2 explains a group's fewer daily steps by more intense exercise. Raising an alternative explanation: U1-15 points to selection into hard courses, U2-17 notes that courses differ in load, U2-10 attributes a drop in stress at the end of the term to when the final survey was answered, U1-5 attributes high GPAs to grading differences between institutions, U1-7 builds a second group to check a result, and U2-14 asks for a comparison within CS majors. Questioning the data: U2-10 calls the many high GPAs a bias and finds no correlation after chaining groups, U2-16 says unfair treatment is under-reported, and U2-9 asks how the characteristics in the sidebar relate to the selected group.}
\tblbands\renewcommand{\arraystretch}{1.21}
\begin{tabular}{B{0.2\textwidth}L{0.07\textwidth}L{\dimexpr0.73\textwidth-6\tabcolsep\relax}}
\toprule
\textbf{Pattern} & \textbf{Who} & \textbf{What the participant said or did} \\
\midrule
\tblshade Treating a group-level pattern as a reason to act & U1-5 & ``\emph{I want to call people more, because I think\dots there was a positive correlation between number of calls and then also decreased stress},'' and likewise for physical activity, although a summary U1-5 had read aloud stated that ``\emph{the data can't say the movement caused it}.'' \\
\tblinner{rowgray}{0.2\textwidth}
\tblshade  & U2-18 & Asked for two measures side by side to ``\emph{directly see the\dots impacts, or, like, the correlations between attendance and GPA}'': ``\emph{if I know people with higher GPAs sleep longer, then I definitely know, oh, I should\dots get more sleep},'' while adding that the two were probably ``\emph{not correlated by much}.'' \\
Explaining a difference without evidence & U2-2 & On a group with fewer daily steps: ``\emph{that might be because their exercise is more intense}.'' \\
\tblshade Raising an alternative explanation & U1-15 & Selection into courses: ``\emph{if you take hard courses, only the really high-achieving students will want to take those hard courses}.'' \\
\tblinner{rowgray}{0.2\textwidth}
\tblshade  & U2-17 & Counting courses hides load: ``\emph{each course has different course load}.'' \\
\tblinner{rowgray}{0.2\textwidth}
\tblshade  & U2-10 & Doubted a drop in stress by the end of the term (``\emph{I don't believe that}'') and, asked about it later, attributed it to when the final survey was answered: ``\emph{everyone\dots would feel, like, relieved if you're done with something}.'' \\
\tblinner{rowgray}{0.2\textwidth}
\tblshade  & U1-5 & Attributed the dataset's higher-than-expected GPAs to grading differences between institutions. \\
\tblinner{rowgray}{0.2\textwidth}
\tblshade  & U1-7 & ``\emph{I don't know if this is the group that I choose that lead to these}'' results; built a second group to check and found it ``\emph{about the same}.'' \\
\tblinner{rowgray}{0.2\textwidth}
\tblshade  & U2-14 & Asked to compare students who sleep more ``\emph{not just to everybody\dots but specifically CS majors}.'' \\
Questioning the data & U2-10 & On the many high GPAs in the dataset: ``\emph{that seems like a bias}''; after chaining groups: ``\emph{seems like there is no correlation}.'' \\
\tblinner{white}{0.2\textwidth}
 & U2-16 & On reports of unfair treatment by friends: ``\emph{a lot of people just don't report it}.'' \\
\tblinner{white}{0.2\textwidth}
 & U2-9 & Asked how the characteristics in the composition sidebar were ``\emph{correlated}'' with the selected group. \\
\bottomrule
\end{tabular}
\end{table*}

{\noindent\textbf{Follow-up interview.} Last part, a short conversation. I'd love to hear your thoughts on what you just explored. There are no right or wrong answers.\par}
\begin{itemize}
    \item \emph{Background.} Before we get into the tool itself, what made you want to do this study, and what were you hoping you might get out of it? Topics: how they have been feeling about college lately, what they were curious or worried about going in, and what they expected the tool to be like.
    \item \emph{Experience and self-reflection.} Can you walk me through what that experience was like for you? What stood out, what stuck, what's still on your mind? Topics: useful patterns or knowledge they took away, moments of engagement or surprise, and whether anything connected to their own life (``When you saw something that related to your own situation, what did you find yourself thinking about?'').
    \item \emph{Outcomes and fit with their goal.} How do you feel about your situation now compared to before, including your confidence, your sense of belonging, and your stress? Topics: what caused any shift, whether the tool changed what feels possible (``Did seeing this data change what you think is achievable for you?''), whether they identified changes they want to make (``Was there anything you saw that made you think `I could actually try that'?''), which view felt most and least useful, and whether a question they came in with was answered.
    \item \emph{Design, failure cases, and trust.} Was there ever a moment where seeing the data made you feel confused or uncomfortable, or made you want to disengage? Topics: anything about the presentation that felt not useful or unfair, whether they believed and understood what they were seeing, whether the data felt like it included people like them, and whether the design pushed them toward uncomfortable comparisons.
    \item \emph{Closing.} Did the tool prompt you to think about making any changes to your habits or routines? Any final thoughts?
\end{itemize}

{\noindent\textbf{Debrief and compensation.}\par}
\begin{itemize}
    \item An Amazon gift card for today's session. Gift cards are delivered by email within 1--2 weeks.
    \item Nothing else is needed from you after today. If you have questions later, email me anytime.
\end{itemize}

\section{Participants' Reasoning About Group Differences}\label{app:reasoning}
Of the nine participants who read a group pattern as a cause or a reason to act (Section~\ref{subsec:findings_exploration}), two did so after reading a causal caveat aloud, and eight while exploring. Of the 13 who offered another explanation or questioned who was in a group, 12 did so unprompted. Five asked for a comparison that holds a factor fixed, four tested an association by building groups, and four asked for a view relating two measures. Table~\ref{tab:association_quotes} gives examples of each.




\end{document}